\documentclass{aa}
\usepackage{amsmath}
\nolinenumbers
\let\linenumbers\relax
\let\nolinenumbers\relax
\usepackage{graphicx}
\usepackage{txfonts}
\usepackage[colorlinks=true,
  linkcolor=magenta,
  citecolor=blue,
  filecolor=magenta,
  urlcolor=magenta,
  ]{hyperref}

\usepackage{float}

\newcommand{\msun}{\mathrm{M}_\odot}
\newcommand{\Mstar}{M_\star}
\newcommand{\Mns}{M_\mathrm{NS}}
\newcommand{\Mtot}{M_\mathrm{tot}}
\newcommand{\Mone}{M_\mathrm{HeS}}
\newcommand{\astar}{a_\star}
\newcommand{\apsr}{a_\mathrm{NS}}
\newcommand{\plx}{\varpi}
\newcommand{\Zg}{Z_\mathrm{G}}
\newcommand{\sjit}{\sigma_\mathrm{J}}
\newcommand{\psrA}{PSR~B1259$-$63}
\newcommand{\starA}{LS~2883}
\newcommand{\psrB}{PSR~J2032+4127}
\newcommand{\starB}{MT91~213}
\newcommand{\kms}{\mathrm{km\,s^{-1}}}

\begin{document}

\title{Tracing two young pulsars back to their stellar nurseries}
\subtitle{Dynamical masses and kinematic ages of PSR~B1259$-$63 and PSR~J2032+4127 from \textit{Gaia} DR4 and pulsar timing}

\author{Johanna M\"uller-Horn\inst{\ref{inst:mpia}, \ref{inst:uni-hd}}\corrauth{mueller-horn@mpia.de}
        \and Sahar Shahaf \inst{\ref{inst:mpia}}
        \and Hans-Walter Rix \inst{\ref{inst:mpia}}
        \and Casey Lam \inst{\ref{inst:ipac}}
        \and Cheyanne Shariat \inst{\ref{inst:caltech}}
        \and Kareem El-Badry \inst{\ref{inst:caltech}}
        \and Tom Maccarone \inst{\ref{inst:utt}}
        \and Ilya Mandel \inst{\ref{inst:monash}, \ref{inst:ozgrav}}
        }
    \institute{Max-Planck-Institut für Astronomie, Königstuhl 17, 69117 Heidelberg, Germany \label{inst:mpia}
    \and {Fakultät für Physik und Astronomie, Universität Heidelberg, Im Neuenheimer Feld 226, 69120 Heidelberg, Germany \label{inst:uni-hd}}
    \and {IPAC, Mail Code 314-6, Caltech, 1200 E. California Blvd., Pasadena CA 91125 \label{inst:ipac}}
    \and {Department of Astronomy, California Institute of Technology, Pasadena, CA 91125, USA \label{inst:caltech}}\and {Department of Physics \& Astronomy, Texas Tech University, Box 41051, Lubbock, TX, 79409-1051, USA \label{inst:utt}}
    \and {School of Physics and Astronomy, Monash University, Clayton, Victoria 3800, Australia \label{inst:monash}}
    \and {The ARC Centre of Excellence for Gravitational Wave Discovery--OzGrav, Australia \label{inst:ozgrav}}
    }
   \date{Received December 21, 2026}

\abstract
{Young pulsars in binaries with massive companions provide rare probes of neutron-star (NS) birth masses and the supernovae that formed them. By combining \textit{Gaia} astrometry of the companion star with pulsar timing, we can dynamically measure the masses of both components and use their present-day kinematics to investigate their formation.
We determined the masses of the two young pulsar--Be star binaries PSR~B1259$-$63/LS~2883 and PSR~J2032+4127/MT91~213 through a joint fit of \textit{Gaia} DR4 epoch astrometry and pulsar-timing orbits, supplemented by published VLBI astrometry for PSR~B1259$-$63. We obtained $M_\mathrm{NS} = 1.46^{+0.16}_{-0.15}\,\mathrm{M}_\odot$ and $M_\star = 14.4^{+1.3}_{-1.2}\,\mathrm{M}_\odot$ for PSR~B1259$-$63/LS~2883, and $M_\mathrm{NS} = 1.94^{+0.29}_{-0.19}\,\mathrm{M}_\odot$ and $M_\star = 16.6^{+4.3}_{-2.6}\,\mathrm{M}_\odot$ for PSR~J2032+4127/MT91~213. The mass of PSR~J2032+4127 places it in the high-mass tail of the observed NS mass distribution.
Using their DR4 kinematics, we traced both binaries back to their proposed birth regions, UBC~525 in the larger Cen~OB1 association and Bica~2 in the core of Cyg~OB2. They move at projected velocities of approximately $30\,\mathrm{km\,s^{-1}}$ relative to these regions and reached their closest approach about 0.3 and 0.2\,Myr ago, respectively.  These kinematic flight times are consistent with the pulsars' characteristic ages.
We further show that symmetric mass loss from a circular pre-supernova orbit cannot reproduce the observed orbits and projected velocities of either binary, pointing to natal kicks or eccentric pre-supernova orbits.
The measured masses, orbital parameters, and kinematic constraints provide the basis for a detailed reconstruction of the supernovae and the progenitor binary systems.
}


\maketitle

\section{Introduction}
\label{sec:intro}

The masses of neutron stars (NSs) and the kicks they receive at birth are both set by the supernova that forms them \citep{OzelFreire2016,Mueller2019}. Some three-dimensional simulations suggest a link between the two, with the most massive NSs forming in the most energetic explosions and receiving the largest kicks \citep{Burrows2024,Mueller2019}. Testing this prediction requires systems for which both the NS mass and the kick can be constrained, but obtaining both is difficult. NS masses are mostly measured in binary systems, where accretion may have changed their birth masses \citep{You2025,Shariat2026,Schiebelbein2026}. Conversely, kick distributions are primarily inferred from the motions of isolated pulsars, whose masses are generally unknown \citep{Hobbs2005,Verbunt2017,DisbergMandel2025}. Moreover, if more massive NSs receive larger kicks, their binaries are more likely to be disrupted, further shaping the mass distribution observed in surviving binaries \citep{Renzo2019,Karim2026}. Few young pulsars have independent dynamical mass measurements that can help overcome these limitations \citep[e.g.][]{ThorsettChakrabarty1999,vanLeeuwen2015}.

Young pulsars in wide orbits around massive stars offer a way to address these challenges. Because they are young and non-recycled, their present masses should closely reflect their birth masses. The post-supernova orbit and the velocity acquired by the binary depend on the mass lost in the explosion and on the natal kick. Together, they can be used to test whether symmetric mass loss alone explains the observed system and to constrain the allowed kick and pre-supernova configuration \citep{Blaauw1961,Hills1983,BrandtPodsiadlowski1995,Kalogera1996}. If the pulsar is sufficiently young, the binary will also not have travelled far from its birth environment. Identifying its birth cluster therefore provides a reference frame for its systemic velocity and an independent estimate of its age.

Measuring the mass of such a pulsar is challenging. Pulse timing determines the orbital period $P$, eccentricity $e$, argument of periastron $\omega$, time of periastron, and projected semi-major axis $x = \apsr\sin i/c$ of the pulsar's orbit with high precision, and hence the mass function (see below). However, it does not determine the orbital inclination $i$ or the mass ratio. In compact relativistic binaries, post-Keplerian effects can break this degeneracy \citep{OzelFreire2016}, but these effects are too small in wide orbits around massive stars. The mass ratio can instead be measured from the motion of the visible companion. For massive stars, however, measuring the few\,$\kms$\ radial-velocity (RV) variations expected from their orbital motion is difficult because their broad spectral lines limit the precision \citep[e.g.][]{Kobulnicky2014,Janssens2025}. Astrometry provides an alternative by directly tracing the on-sky motion of the luminous star. Since the NS is dark, the photocentre motion follows the visible companion, whose orbit gives the angular semi-major axis $a_0$, inclination $i$ and longitude of the ascending node $\Omega$. Combined with $x$ from pulsar timing and the parallax, $a_0$ yields the mass ratio and total mass, and hence the individual masses. \citet{TomsickMuterspaugh2010} proposed this approach for high-mass X-ray binaries using the planned \textit{SIM Lite} mission. \textit{Gaia} DR4 now makes it possible \citep{GaiaMission2016,GaiaDR4Brown2026}, providing epoch astrometry over 66 months of observations \citep{Hernandez2026}. For our targets ($G = 9.7$ and 11.4), the median per-transit uncertainty is about 0.03\,mas (Table~\ref{tab:inputs}), sufficient to detect photocentre orbits with $a_0 \gtrsim 0.1$\,mas.

In this work, we applied this method to two young pulsars, \psrA\ and \psrB, both in wide, highly eccentric orbits around Be stars. \psrA\ \citep{Johnston1992}, the prototype of the gamma-ray binaries \citep{Dubus2013}, orbits LS~2883. The binary has been associated with the young stellar association Cen~OB1 \citep{Shannon2014,MillerJones2018} and, more recently, with the open cluster UBC~525 \citep{Zhou2025}. Previous estimates of its natal kick assumed $\Mns = 1.4\,\msun$ and range from no kick to about 100\,$\kms$ \citep{Shannon2014,Fortin2022,DashwoodBrown2026}. \psrB\ \citep{Abdo2009,Camilo2009} orbits MT91~213 in the young stellar association Cyg~OB2 \citep{Lyne2015,Ho2017}, and its proper motion identifies it as a runaway candidate \citep{Berlanas2020}. Its periastron passage on November 13, 2017 fell within the \textit{Gaia} DR4 observing window, and \citet{Luo2026} recently published a timing solution covering this passage.

We measured the stellar and pulsar masses in both binaries by jointly fitting the \textit{Gaia} DR4 epoch astrometry and pulsar-timing orbits, supplemented by Very Long Baseline Interferometry (VLBI) measurements for \psrA\ (Sects.~\ref{sec:data}--\ref{sec:results}). After our initial analysis and manuscript draft, two independent analyses of \starA\ using the same \textit{Gaia} and VLBI data were posted by \citet{Li2026} and \citet{Moldon2026}. Our analysis provides an independent measurement for this system and extends the method to \psrB, for which we obtained the first dynamical mass constraints. We then used the DR4 kinematics of the binaries and nearby young clusters to trace their motion back to their proposed birth regions and to estimate their kinematic flight times (Sect.~\ref{sec:results}). In Sect.~\ref{sec:discussion}, we compare the NS masses with the observed population and supernova models, test whether symmetric mass loss without a natal kick can explain the present-day orbits and motions, and compare the Be-star masses with previous estimates. Section~\ref{sec:conclusions} summarises our results.

\section{Data}
\label{sec:data}

We used pulsar timing, \textit{Gaia} DR4 epoch astrometry and, for \psrA, VLBI astrometry to measure the binary masses. The kinematic analysis additionally uses DR4 astrometry of neighbouring stars and clusters. Table~\ref{tab:inputs} summarises the data for both systems.

\subsection{Timing orbits}
\label{sec:timing}

For \psrA, we used the timing orbit of \citet{Shannon2014}, based on Parkes observations over six periastron passages. For \psrB, we used the timing orbit of \citet{Luo2026}, based on \textit{Fermi}-LAT observations covering its 2017 periastron passage. Both provide the orbital period, eccentricity, argument and time of periastron, and projected semi-major axis of the pulsar's orbit, with relative uncertainties of at most ${\approx}\,10^{-4}$. These uncertainties are too small for the astrometric data to improve upon, so we held the timing parameters fixed. The measured secular changes $\dot\omega$ and $\dot x$ for \psrA\ are negligible (Appendix~\ref{app:orbit}).

\subsection{\textit{Gaia} DR4 epoch astrometry}
\label{sec:gaia}

The DR4 non-single-star pipeline \citep{Arenou2026} provides no orbital solution for either target\footnote{DR4 does, however, publish an acceleration solution for MT91~213.}. We therefore fitted the orbits directly to the DR4 epoch astrometry \citep{Hernandez2026}. For each CCD crossing of a transit, DR4 provides the along-scan (AL) position of the source relative to a reference point, its formal uncertainty, the scan angle $\psi$ and the AL parallax factor $f_{\plx}$.

We used only the CCD measurements accepted by the astrometric solution (AGIS). The epoch positions assume the source colour from DR3 photometry, $\tilde\nu_\mathrm{eff}$ (\texttt{nu\_eff\_used\_in\_astrometry}), and do not account for the pseudocolour $\hat\nu_\mathrm{eff}$ (\texttt{pseudocolour}) fitted in the DR4 source solution \citep[][Sect.~2.3 and Appendix~D.1]{Hernandez2026}. We therefore applied the correction $C_w\,(\hat\nu_\mathrm{eff} - \tilde\nu_\mathrm{eff})$ to each position, where $C_w$ is the chromaticity of the observation (\texttt{colour\_factor\_al}). This correction is 0.05\,mas for LS~2883 and negligible for MT91~213. We then combined the CCD positions within each transit into a single AL position $w_k$, with uncertainty $\sigma_k$ and time $t_k$, using their inverse-variance weighted mean after iterative $5\sigma$ clipping.

The formal uncertainties exclude the source excess noise (\texttt{agis\_source\_excess\_noise}). For our targets this term mostly reflects the orbital motion that we model, so we did not include it. Instead, we added a jitter $\sjit$ in quadrature to each $\sigma_k$ to account for any remaining noise, including correlated errors between the CCDs of a transit. We also accounted for the DR4 parallax zero point, $Z$, defined by $\plx_\mathrm{Gaia} = \plx + Z$. We centred its prior on the per-source estimate $\Zg$ (\texttt{tentative\_parallax\_bias}; \citealt{Lindegren2026}), and included $Z$ in the astrometric model through the parallax factor (Sect.~\ref{sec:model}; \citealt{Kervella2026}).

\subsection{VLBI astrometry of \psrA}
\label{sec:vlbi}

\citet{MillerJones2018} measured the position of \psrA\ relative to the phase calibrator J1256$-$6449 at 11 epochs with the Australian Long Baseline Array and we fitted their positions directly\footnote{We used the updated reference frame adopted by \citet[][their Table~A.1]{Moldon2026}}. The median uncertainties are 0.14\,mas in right ascension and 0.15\,mas in declination. The position of the calibrator is uncertain by 0.40 in right ascension and 0.59\,mas in declination, with these uncertainties common to all epochs. We accounted for this by including a constant offset between the VLBI and \textit{Gaia} positions in our model (Sect.~\ref{sec:model}).

\subsection{Neighbouring stars and clusters}
\label{sec:neighbours}

To trace the binaries back to their birth regions (Sect.~\ref{sec:birth}), we used the open-cluster catalogue of \citet{HuntReffert2023}, based on \textit{Gaia} DR3, which provides cluster centres, half-number radii $r_{50}$, distances and isochrone ages. For each candidate birth cluster, we matched the catalogue members to the DR4 astrometry, retained members with $G < 16$ and corrected their parallaxes for the zero point. After iterative $3\sigma$ clipping, the mean proper motion and intrinsic dispersion of the members, together with their weighted mean parallax, defined the reference frame of the cluster. Independently of the member lists, we selected DR4 sources with an ESP-HS effective temperature above 10\,000\,K \citep[\texttt{gaiadr4.ap\_hot};][]{Creevey2026} and $G < 15$, within $\max(2r_{50}, 0.25\degr)$ of the cluster centre and within 0.06\,mas of the cluster parallax. We applied the same clipping procedure to this sample.

\begin{table*}

\caption{The data: \textit{Gaia} DR4, pulse timing and VLBI astrometry of the two systems.}
\label{tab:inputs}
\centering
\setlength{\tabcolsep}{6pt}
\begin{tabular}{lcc}
\hline\hline
 & LS 2883 / \psrA & MT91 213 / \psrB \\
\hline
\texttt{source\_id} & 5862299960127967488 & 2067835682818358400 \\
$\alpha$, $\delta$ (ICRS, epoch J2017.5) [deg] & 195.698482, $-63.835731$ & 308.054668, $+41.456759$ \\
$G$ [mag] & 9.65 & 11.38 \\
$\plx_\mathrm{Gaia}$, single-star solution [mas] & $0.386 \pm 0.010$ & $0.558 \pm 0.017$ \\
$\Zg$ [mas] & $-0.059$ & $-0.052$ \\
Transits used (in the epoch astrometry) & 105 (119) & 90 (100) \\
Time span [d] & 1876 & 1894 \\
Median $\sigma_k$ [mas] & 0.035 & 0.028 \\
\noalign{\medskip}
Pulse timing reference & \citet{Shannon2014} & \citet{Luo2026} \\
Pulse frequency $\nu$ [s$^{-1}$] & 20.93692420(15) & 6.98086577(1) \\
$\dot \nu$ [$10^{-13}$ s$^{-2}$] & $-$9.989(5) & $-$5.6636(7) \\
Characteristic age $\tau_c = -\nu/2\dot \nu$ [Myr] & 0.332 & 0.195 \\
$P_\mathrm{orb}$ [d] & 1236.724526(6) & 19111(2) \\
$e$ & 0.86987970(6) & 0.979889(2) \\
$T_\mathrm{peri}$ [MJD] & 53071.2447290(7) & 58070.7351(1) \\
$\omega_\mathrm{NS}$ [deg] & 138.665013(11) & 29.9680(2) \\
$\dot\omega$ [$10^{-5}$\,deg\,yr$^{-1}$] & 7.81(3) & -- \\
$x$ [lt-s] & 1296.27448(14) & 12613.3(9) \\
$\dot x$ [$10^{-11}$ lt-s\,s$^{-1}$] & 2.100(8) & -- \\
$f(M)$ [$\msun$] & 1.529 & 5.899 \\
\noalign{\medskip}
VLBI astrometry reference & {\citealt{MillerJones2018}} & \\
{VLBI positions} & {11} & {--} \\
{Time span of the VLBI positions [MJD]} & {56368.6--57977.2} & {--} \\
\hline
\end{tabular}
\singlespacing
\tablefoot{Timing uncertainties
of the last digits in parentheses; $f(M)$ from Eq.~(\ref{eq:fm}).}
\end{table*}

\section{Method}
\label{sec:method}

We jointly fitted the timing, \textit{Gaia}, and VLBI data in a Bayesian framework. For a given set of masses and orbital orientation, we predicted the motion of the stellar companion on the sky (Sect.~\ref{sec:model}) and compared it with the astrometric measurements (Sect.~\ref{sec:likelihood}). The timing orbit fixes the orbital period, eccentricity, phase and argument of periastron, as well as the projected semi-major axis of the pulsar's orbit. Since the NS is optically dark, \textit{Gaia} measures the motion of the stellar companion around the binary barycentre. This constrains its angular semi-major axis, $a_0$, and the orbital inclination $i$, longitude of the ascending node $\Omega$ and parallax $\plx$. Combined with the timing measurements, these astrometric constraints yield the individual component masses.

\subsection{From the masses to the motion on the sky}
\label{sec:model}

The position of the star on the sky, $\boldsymbol r_\star = (\Delta\alpha_*, \Delta\delta)$ towards east and north with $\Delta\alpha_* = \Delta\alpha\cos\delta$, relative to the reference point of the epoch astrometry, is the sum of the barycentric motion, the parallax displacement and the orbital motion,
\begin{equation}
  \boldsymbol r_\star(t) =
  \underbrace{\boldsymbol r_0 + \boldsymbol\mu\,\Delta t}_{\text{barycentre}}
  + \underbrace{(\plx + Z)\,\boldsymbol{p}(t)}_{\text{parallax}}
  + \underbrace{a_0\,\boldsymbol{u}(t)}_{\text{orbit}} .
  \label{eq:motion}
\end{equation}
The barycentre moves on a straight line, with offset $\boldsymbol r_0$ at J2017.5 and proper motion $\boldsymbol\mu$, and $\Delta t$ is the time since J2017.5 in years. The parallax displacement $\boldsymbol{p}(t)$, per mas of parallax, follows the orbit of \textit{Gaia} around the Sun, and its amplitude $\plx + Z$ is the parallax on the \textit{Gaia} scale. The orbital motion is the angular semi-major axis of the star's orbit, $a_0$, times its path on the sky in units of $a_0$, $\boldsymbol u(t)$, which depends on the timing elements, the inclination $i$ and the longitude of the node $\Omega$ (Appendix~\ref{app:orbit}).

The masses set the size of the orbit. Kepler's third law gives the semi-major axis of the relative orbit, $a = (\Mtot P_\mathrm{orb}^2)^{1/3}$, in au for $\Mtot = \Mstar + \Mns$ in $\msun$ and $P_\mathrm{orb}$ in years. With the mass ratio $q \equiv \Mns/\Mstar$, the star and the pulsar orbit the barycentre at
\begin{equation}
  \astar = \frac{q}{1+q}\,a, \qquad \apsr = \frac{1}{1+q}\,a, \qquad
  \frac{\astar}{\apsr} = q ,
  \label{eq:sizes}
\end{equation}
and the angular semi-major axes of the two orbits, set by the true parallax, are $a_0 = \astar\plx$ and $\alpha = \apsr\plx$. The timing links the masses to the inclination,
\begin{equation}
  x c = \apsr \sin i ,
  \label{eq:inclination}
\end{equation}
so masses with $\apsr < xc$ are excluded. With Kepler's law, Eq.~(\ref{eq:inclination}) gives the mass function, which the timing alone determines,
\begin{equation}
  f(M) \equiv \frac{4\pi^2}{G} \frac{(x c)^3}{P_\mathrm{orb}^2} = \frac{(\Mstar\sin i)^3}{(\Mstar + \Mns)^2} .
  \label{eq:fm}
\end{equation}
The pulsar moves on an orbit of the same shape, opposite the star.
VLBI measures its position at epoch $t_m$, relative to the same point,
\begin{equation}
  \boldsymbol v_m = \underbrace{\boldsymbol r_0 + \boldsymbol\mu\,\Delta t_m + \boldsymbol r_\mathrm{F} + \plx\,\boldsymbol p_\oplus(t_m) - \alpha\,\boldsymbol u(t_m)}_{\hat{\boldsymbol v}_m} + \boldsymbol\epsilon_m ,
  \label{eq:vlbi}
\end{equation}
where $\hat{\boldsymbol v}_m$ is the model and $\boldsymbol\epsilon_m$ the measurement noise. It shares the barycentric motion with the star, but its parallax displacement $\plx\,\boldsymbol p_\oplus$ follows the orbit of the Earth and contains the true parallax, because $Z$ applies only to the \textit{Gaia} data. The constant $\boldsymbol r_\mathrm{F}$ is the offset between the VLBI and \textit{Gaia} frames, including the error of the calibrator position.

\textit{Gaia} measures one dimension of $\boldsymbol r_\star$, the position along the scan direction $\boldsymbol s_k = (\sin\psi_k, \cos\psi_k)$ of transit $k$,
\begin{equation}
  w_k = \underbrace{\boldsymbol s_k \cdot \boldsymbol r_\star(t_k)}_{\hat w_k} + \epsilon_k ,
  \label{eq:al}
\end{equation}
where $\hat w_k$ is the model and $\epsilon_k$ the measurement noise. The projection $\boldsymbol s_k \cdot \boldsymbol p(t_k)$ is the AL parallax factor $f_{\plx,k}$ that DR4 provides. Both models are linear in the barycentric parameters $\boldsymbol\beta = (\boldsymbol r_0, \boldsymbol\mu)$, extended by $\boldsymbol r_\mathrm{F}$ for \psrA, and we marginalised over them analytically (Sect.~\ref{sec:priors}).

\subsection{The joint likelihood}
\label{sec:likelihood}

We treated the \textit{Gaia} noise as Gaussian and independent between transits, with the formal uncertainties inflated by the jitter, $\mathsf V = \mathrm{diag}(\sigma_k^2 + \sjit^2)$. For the vectors $\boldsymbol w$ and $\hat{\boldsymbol w}$ of the measured and model AL positions,
\begin{equation}
  \ln\mathcal{L}_\mathrm{G} = -\frac{1}{2}\,(\boldsymbol w - \hat{\boldsymbol w})^\mathsf{T}\,\mathsf V^{-1}(\boldsymbol w - \hat{\boldsymbol w}) - \frac{1}{2}\ln\det(2\pi\mathsf V) .
  \label{eq:LG}
\end{equation}
The VLBI positions of \psrA\ enter in the same way, with the published uncertainties $\mathsf C_m = \mathrm{diag}(\sigma_{\alpha,m}^2, \sigma_{\delta,m}^2)$ and no jitter,
\begin{equation}
  \ln\mathcal{L}_\mathrm{V} = -\frac{1}{2}\sum_m (\boldsymbol v_m - \hat{\boldsymbol v}_m)^\mathsf{T}\,\mathsf C_m^{-1}(\boldsymbol v_m - \hat{\boldsymbol v}_m) + \mathrm{const} .
  \label{eq:LV}
\end{equation}
For MT91~213 there are no VLBI data, and $\mathcal{L}_\mathrm{V} \equiv 1$. Apart from $Z$ and $\sjit$, which belong to \textit{Gaia}, and $\boldsymbol r_\mathrm{F}$, which belongs to VLBI, the two data sets share all parameters.
Because we held the timing elements fixed, the timing contributes only through $x$. For given masses and an isotropically oriented orbit, the probability density of the measured $x$ is
\begin{equation}
  \mathcal{L}_\mathrm{tim}(\Mstar,\Mns) \propto \frac{\sin^2 i}{x\,|\cos i|} ,
  \label{eq:Ltim}
\end{equation}
with $i$ from Eq.~(\ref{eq:inclination}), as Appendix~\ref{app:orientation} shows. The likelihood of all data is the product of the three factors, $\mathcal{L} = \mathcal{L}_\mathrm{G}\,\mathcal{L}_\mathrm{V}\,\mathcal{L}_\mathrm{tim}$.

\subsection{Posterior and sampling}
\label{sec:priors}

We split the parameters into the non-linear parameters
\begin{equation}
  \boldsymbol\theta = (\Mstar, \Mns, \Omega, \plx, Z, \sjit)
  \label{eq:theta}
\end{equation}
and the linear barycentric parameters $\boldsymbol\beta$ (Sect.~\ref{sec:model}). The posterior of $\boldsymbol\theta$, marginalised over $\boldsymbol\beta$, is
\begin{equation}
  p(\boldsymbol\theta\,|\,\mathrm{data}) \propto p(\boldsymbol\theta)\,\mathcal{L}_\mathrm{tim}(\boldsymbol\theta) \int p(\boldsymbol\beta)\,\mathcal{L}_\mathrm{G}(\boldsymbol\theta, \boldsymbol\beta)\,\mathcal{L}_\mathrm{V}(\boldsymbol\theta, \boldsymbol\beta)\,\mathrm{d}\boldsymbol\beta ,
  \label{eq:prior}
\end{equation}
with a flat prior $p(\boldsymbol\beta)$. Because the models are linear in $\boldsymbol\beta$ and the noise is Gaussian, we evaluated the integral analytically and sampled $p(\boldsymbol\theta\,|\,\mathrm{data})$ with \texttt{emcee} \citep{ForemanMackey2013}.
For each posterior sample, we drew $\boldsymbol\beta$ from its conditional posterior to obtain the proper motions used in Sect.~\ref{sec:birth}.
We adopted uniform priors on the masses, over 1--100\,$\msun$ for the star and 0.1--10\,$\msun$ for the NS, and on $\plx$ (0.01--10\,mas), $\Omega$ (0--360\degr) and $\sjit$ (zero to ten times the median $\sigma_k$). For $Z$, we adopted a Gaussian prior centred on $\Zg$, with widths of 2.3 and 2.4\,$\mu$as for LS~2883 and MT91~213 \citep{Lindegren2026,Kervella2026}. The results are insensitive to the tested priors; only omitting the zero-point correction altogether changes the masses of \starA\ (Appendix~\ref{app:variants}).

\section{Binary masses, orbits, and birth regions}
\label{sec:results}

\begin{figure*}
  \centering
  \includegraphics[width=0.95\textwidth]{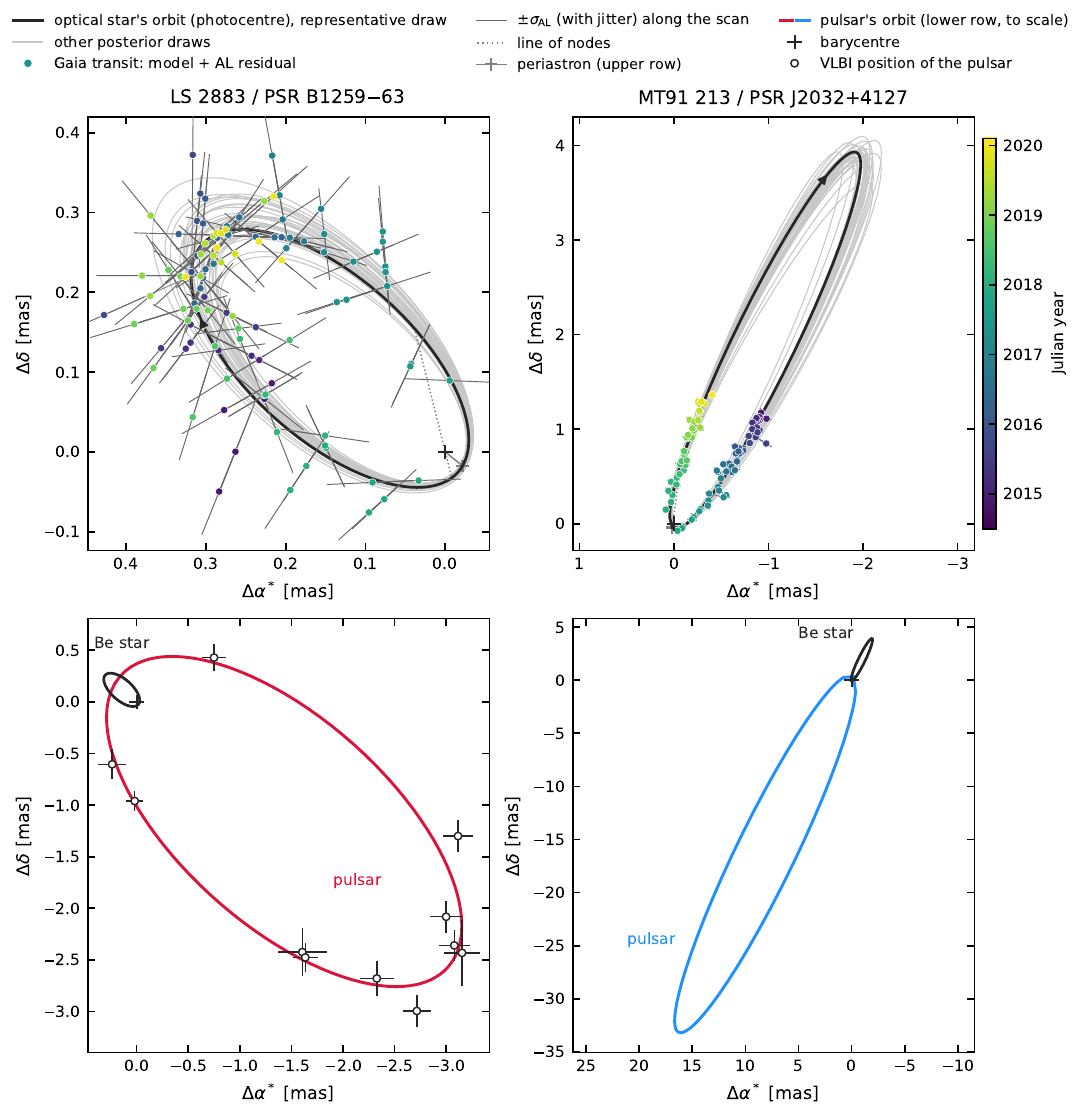}
  \caption{Orbits on the sky. Top: the photocentre orbit of a representative posterior draw (posterior draws in
           grey), with each transit's AL measurement drawn as a bar along its scan direction, coloured by time; nodes
           and direction of motion are marked. Bottom: both orbits of the same draw to scale (pulsar in colour,
           optical star in black).}
  \label{fig:sky}
\end{figure*}

\begin{figure*}
  \centering
  \includegraphics[width=\textwidth]{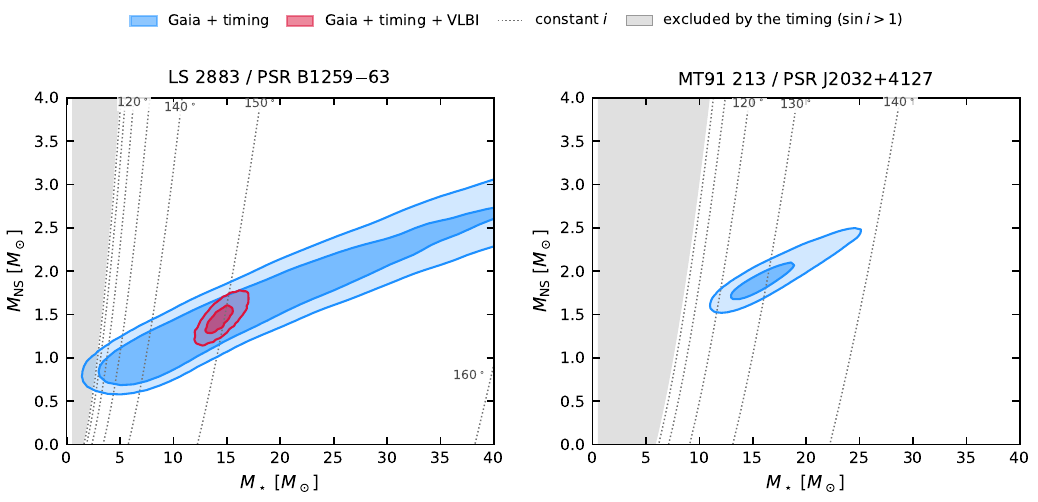}
  \caption{Posterior distributions in the stellar mass -- pulsar mass plane (68\% and 95\% contours) inferred from \textit{Gaia} and timing (blue) and, for LS~2883, including also VLBI data (red). Dotted lines show lines of constant inclination. Grey shaded areas indicate masses excluded by the timing (for which the mass function would need $\sin i > 1$). We find NS masses of $\Mns = 1.46^{+0.16}_{-0.15}\,\msun$ and $1.94^{+0.29}_{-0.19}\,\msun$, and stellar masses $\Mstar = 14.4^{+1.3}_{-1.2}\,\msun$ and $16.6^{+4.3}_{-2.6}\,\msun$ for \starA/\psrA\ and \starB/\psrB, respectively.}
  \label{fig:massmass}
\end{figure*}

Our inferred parameters are summarised in Table~\ref{tab:results}, which reports the posterior medians and 16th--84th percentile intervals. Figure~\ref{fig:sky} illustrates the inferred orbits on the sky. The corresponding constraints on the binary masses are shown in Fig.~\ref{fig:massmass}.

\begin{table}
\caption{Orbital and physical parameters of \starA\ and \starB\ inferred from the joint astrometric and timing analysis (median and 16th--84th percentiles).}
\label{tab:results}
\centering
\onehalfspacing
\setlength{\tabcolsep}{10pt}
\begin{tabular}{lcc}
\hline\hline
 & LS 2883 & MT91 213 \\
\hline
$M_\star$ [$M_\odot$] & $14.4^{+1.3}_{-1.2}$ & $16.6^{+4.3}_{-2.6}$ \\
$M_\mathrm{NS}$ [$M_\odot$] & $1.46^{+0.16}_{-0.15}$ & $1.94^{+0.29}_{-0.19}$ \\
$M_\mathrm{tot}$ [$M_\odot$] & $15.9^{+1.5}_{-1.3}$ & $18.5^{+4.6}_{-2.8}$ \\
$q = M_\mathrm{NS}/M_\star$ & $0.101^{+0.007}_{-0.007}$ & $0.117^{+0.009}_{-0.011}$ \\
$i$ [deg] & $149.7^{+1.0}_{-1.0}$ & $130.3^{+5.2}_{-4.5}$ \\
$\Omega$ [deg] & $191.1^{+1.3}_{-1.4}$ & $353.8^{+1.8}_{-1.8}$ \\
$\varpi$ [mas] & $0.443^{+0.011}_{-0.011}$ & $0.618^{+0.010}_{-0.010}$ \\
$d$ [pc] & $2259^{+58}_{-56}$ & $1617^{+26}_{-25}$ \\
$Z$ [$\mu$as] & $-58.8^{+2.3}_{-2.2}$ & $-52.1^{+2.4}_{-2.4}$ \\
$a_0$ [mas] & $0.231^{+0.016}_{-0.016}$ & $2.395^{+0.053}_{-0.054}$ \\
$\alpha$ [mas] & $2.28^{+0.05}_{-0.05}$ & $20.51^{+1.79}_{-1.25}$ \\
$a$ [au] & $5.67^{+0.17}_{-0.16}$ & $37.02^{+2.87}_{-1.97}$ \\
$a_\star$ [au] & $0.521^{+0.038}_{-0.037}$ & $3.873^{+0.103}_{-0.101}$ \\
$a_\mathrm{NS}$ [au] & $5.15^{+0.16}_{-0.15}$ & $33.15^{+2.89}_{-1.99}$ \\
$a(1-e)$ [au] & $0.737^{+0.022}_{-0.021}$ & $0.745^{+0.058}_{-0.040}$ \\
$a(1+e)$ [au] & $10.6^{+0.3}_{-0.3}$ & $73.3^{+5.7}_{-3.9}$ \\
$K_\star$ [km\,s$^{-1}$] & $4.69^{+0.34}_{-0.35}$ & $8.42^{+0.66}_{-0.78}$ \\
$\mu_{\alpha*}$ [mas\,yr$^{-1}$] & $-6.985^{+0.005}_{-0.005}$ & $-3.143^{+0.016}_{-0.017}$ \\
$\mu_\delta$ [mas\,yr$^{-1}$] & $-0.509^{+0.006}_{-0.006}$ & $-0.514^{+0.007}_{-0.007}$ \\
$\sigma_\mathrm{J}$ [mas] & $0.046^{+0.005}_{-0.005}$ & $0.041^{+0.005}_{-0.005}$ \\
\hline
\end{tabular}
\singlespacing
\tablefoot{$a(1 \mp e)$ are periastron and apastron separations; $K_\star$ is the predicted RV semi-amplitude of the star. 95\% intervals: $\Mns$ 1.18--1.79 and 1.61--2.76\,$\msun$,
$\Mstar$ 12.2--17.1 and 12.3--29.4\,$\msun$.}
\end{table}

\subsection{\starA\ / \psrA\ masses and binary orbit}
\label{sec:res_b1259}

\textit{Gaia} detects the photocentre orbit of \starA\ with an angular semi-major axis of $a_0 = 0.231^{+0.016}_{-0.016}$\,mas. Combining the \textit{Gaia}, timing and VLBI constraints, we infer a pulsar mass of $\Mns = 1.46^{+0.16}_{-0.15}\,\msun$ (95\% interval 1.18--1.79\,$\msun$) and a stellar mass of $\Mstar = 14.4^{+1.3}_{-1.2}\,\msun$, corresponding to a mass ratio of $q = 0.101^{+0.007}_{-0.007}$. The inferred orbital inclination is $i = (149.7^{+1.0}_{-1.0})\degr$, consistent with the value of $154 \pm 3\degr$ from the VLBI data alone \citep{MillerJones2018} at the $1.4\sigma$ level. We obtain a distance of $d = 2259^{+58}_{-56}$\,pc. The centre-of-mass proper motion from \textit{Gaia} and timing alone, $(-6.985 \pm 0.005, -0.508 \pm 0.006)$\,mas\,yr$^{-1}$, agrees with the VLBI proper motion of the pulsar \citep[$-7.01 \pm 0.03, -0.53 \pm 0.03$\,mas\,yr$^{-1}$;][]{MillerJones2018}. The stellar mass is lower than the earlier evolutionary estimate (Sect.~\ref{sec:progenitor}).
\citet{Moldon2026} independently fitted the same \textit{Gaia}, VLBI, and timing data and obtained consistent masses, $\Mns = 1.37^{+0.15}_{-0.14}\,\msun$ and $\Mstar = 13.8^{+1.2}_{-1.1}\,\msun$. The small differences arise mainly from their fixed noise terms, where we fitted an extra jitter term.
\citet{Li2026} fitted the \textit{Gaia} and VLBI data without a parallax zero-point correction and obtained $\Mns = 2.01^{+0.42}_{-0.36}\,\msun$ and $\Mstar = 19.8^{+3.5}_{-3.4}\,\msun$, similar to our fit with $Z = 0$ (Appendix~\ref{app:variants}).

\subsection{\starB\ / \psrB\ masses and binary orbit}
\label{sec:res_j2032}

\textit{Gaia} DR4 brackets the 2017 periastron passage, with the nearest transits occurring 10\,d before and 58\,d after $T_\mathrm{peri}$. Combining the \textit{Gaia} astrometry with the timing solution of \citet{Luo2026}, we infer an angular semi-major axis of $a_0 = 2.395^{+0.053}_{-0.054}$\,mas and an orbital inclination of $i = 130.3^{+5.2}_{-4.5}$\degr. The resulting masses are $\Mns = 1.94^{+0.29}_{-0.19}\,\msun$
(95\% interval 1.61--2.76\,$\msun$) and $\Mstar = 16.6^{+4.3}_{-2.6}\,\msun$, with a mass ratio
of $q = 0.117^{+0.009}_{-0.011}$ and a distance of $d = 1617^{+26}_{-25}$\,pc (Table~\ref{tab:results}). The stellar mass is consistent with earlier estimates (Sect.~\ref{sec:progenitor}).
The mass uncertainties are dominated by the inclination uncertainty, since
$\Mstar \propto \sin^{-3} i$, while $\Mns$ and $i$ are strongly correlated (Fig.~\ref{fig:corner_mt}).
To our knowledge, this is the first dynamical mass measurement of this NS. These masses are conditional on the timing solution of \citet{Luo2026}; the earlier solutions of \citet{Ho2017} imply implausible masses (Appendix~\ref{app:timing_variants}).

\subsection{Velocities and birth regions}
\label{sec:birth}

\begin{figure*}[ht]
  \centering
  \includegraphics[width=\textwidth]{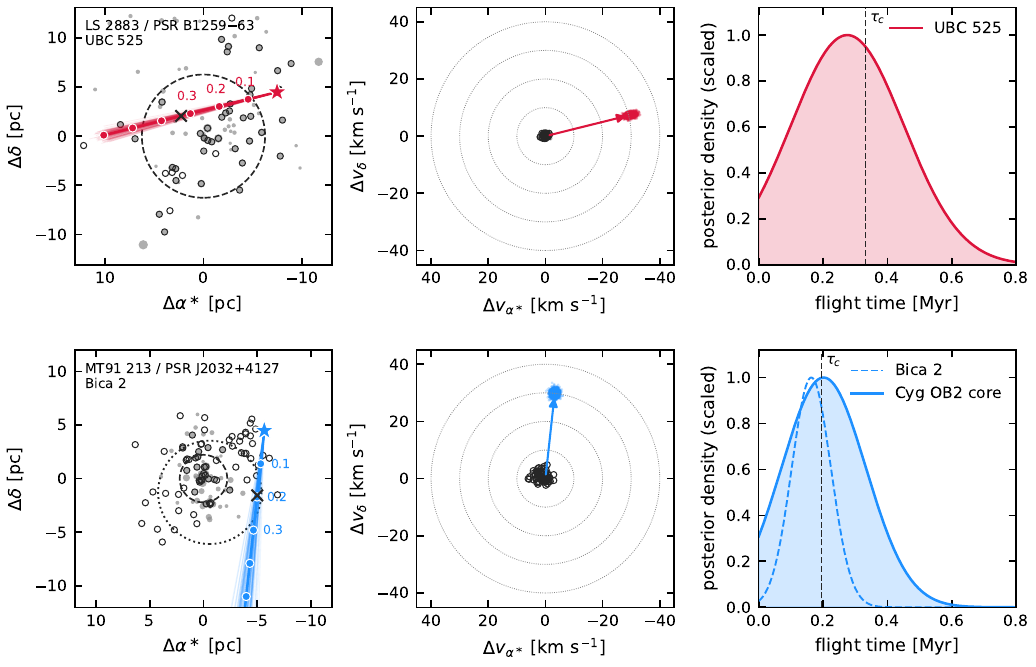}
  \caption{Past trajectories and possible birth regions of the pulsar binaries. Left: sky positions relative to the centre of the cluster (UBC~525, Bica~2), in parsecs at the cluster distance. Grey dots show Gaia DR4 cluster members and open circles mark hot stars. The dashed circles indicate the half-number radius $r_{50}$; for MT91~213, the dotted circle marks the Cyg~OB2 core ($r_\mathrm{eff}$), adopted for the flight time. Thin lines show the past trajectories for 150 posterior samples, with dots marking 0.1\,Myr intervals and crosses indicating the positions one characteristic age ago. Middle: velocities relative to the mean motion of the cluster members (grey: members; open circles: hot stars; coloured: binary). Right: posterior distributions of the kinematic flight times, for MT91~213 from Bica~2 (dashed) and from the adopted Cyg~OB2 core (solid), with the pulsar characteristic ages indicated by vertical dashed lines.}
  \label{fig:birth}
\end{figure*}

The orbital fits provide the systemic proper motions of both binaries (Table~\ref{tab:results}), allowing us to trace their motion back in time and investigate their birth regions. Massive stars typically form in clusters and associations. We therefore searched the catalogue of \citet{HuntReffert2023} for young clusters within $1\degr$ of each binary, at a consistent distance (within 15\%) and with ages below 10\,Myr, as expected for systems containing massive OB stars (see Sect.~\ref{sec:neighbours}). The mean DR4 motion of the members of the selected cluster served as the reference frame for the velocity of each binary.

\textit{LS~2883.} The cluster UBC~525, originally identified by \citet{CastroGinard2020}, satisfies these criteria. It has 173 catalogue members and an isochrone age of $9.0$ ($5.8$--$14.0$)\,Myr. The mean corrected DR4 parallax of its 85\, members with good astrometry is $0.4576 \pm 0.0011$\,mas ($2185$\,pc), consistent with the binary parallax at the $1.3\sigma$ level. These members share a coherent motion, with velocity dispersions of $0.7$ and $0.5$\,$\kms$ along the two sky coordinates. The mean motion of the 46 hot stars around the cluster (Sect.~\ref{sec:neighbours}) agrees with that of the members to within $0.2\,\kms$.
LS~2883 lies $9.0$\,pc from the cluster centre and moves away from it at $30.6^{+1.1}_{-1.0}\,\kms$ (Fig.~\ref{fig:birth}). Tracing its motion backwards, the system passed within $2.6$\,pc ($0.4\,r_{50}$) of the cluster centre $0.28$\,Myr ago. UBC~525 lies within the larger Cen~OB1 association. The association of PSR~B1259$-$63/LS~2883 with Cen~OB1 was already proposed by \citet{Shannon2014} and supported by the kinematic analysis of \citet{MillerJones2018}. More recently, \citet{Zhou2025} independently identified UBC~525 as a likely parent cluster of PSR~B1259$-$63 using Gaia DR3 data. The velocity dispersion of UBC~525 is about six times smaller than that of the Cen~OB1 members in DR4 ($3.6$ and $3.1$\,$\kms$), so the cluster provides a much sharper reference frame for the motion of the binary.

\textit{MT91~213.} The system is located in the Cyg~OB2 association, as already established by \citet{Lyne2015} and subsequent studies.
The only cluster that satisfies our criteria is Bica~2 \citep{Bica2003}, near the core of the association. Its 68 DR4 members have a velocity dispersion of $0.8\,\kms$, and their mean motion agrees to within $1.4\,\kms$ with those of the 133 Cyg~OB2 members of \citet{Wright2015} in DR4 and of the hot stars around the cluster. MT91~213 lies $7.1$\,pc from the centre of Bica~2 and moves away from it at $30.0^{+0.9}_{-0.9}\,\kms$, almost due north. This velocity is more than ten times the velocity dispersion of the Cyg~OB2 members in DR4 ($2.1$ and $2.7\,\kms$), supporting the classification of MT91~213 as a runaway candidate. Tracing its motion backwards, the system passed within $5.1$\,pc ($2.3\,r_{50}$) of the cluster centre $0.16$\,Myr ago. Bica~2 ($r_{50} = 4.7\arcmin$) is, however, much smaller than the region occupied by the massive stars of Cyg~OB2. For the flight time (Sect.~\ref{sec:ages}), we therefore adopted the Cyg~OB2 core as the birth region, with the centre of mass and effective radius ($r_\mathrm{eff} = 10.1\arcmin$) of \citet{Wright2016}; its centre lies $3.0\arcmin$ from that of Bica~2 (Fig.~\ref{fig:birth}, left).

We also attempted to constrain the line-of-sight velocities using \textit{Gaia} DR4 and archival spectra (Appendix~\ref{app:rv}). The strongest photospheric lines are filled in or dominated by disc emission, so we estimated the systemic velocities from circumstellar emission lines. These can be shifted by disc asymmetries and are therefore subject to additional systematic uncertainties \citep{Panoglou2016,Rubio2025,Janssens2025}. For LS~2883, the inferred RV implies a 3D velocity of $39.0^{+3.3}_{-3.0}\,\kms$ relative to UBC~525 (with the mean RV of Cen~OB1 as a proxy for that of the cluster), pointing away from us, approximately $+38\degr$ out of the plane of the sky. For MT91 213, the RVS value is too uncertain to constrain the line-of-sight motion. The formally more precise archival H$\alpha$ value would imply $\Delta V_r \approx +13\,\kms$ relative to Bica 2, but rests on a single disc emission line and may not be robust.

\subsection{Flight times and ages}
\label{sec:ages}

We estimated the kinematic flight time from each proposed birth region by tracing the binary's motion backwards relative to the cluster (Fig.~\ref{fig:birth}). Over the short timescales considered ($\lesssim 1$\,Myr), the binary and its birth region experience nearly the same Galactic acceleration, so we approximated their relative motion as linear on the sky.
We assumed that the binary's birth position follows a two-dimensional Gaussian centred on the cluster, with a dispersion $\sigma = r_{50}/1.1774$ in each coordinate, where $r_{50}$ is the cluster half-number radius. For \starB, we used the centre and effective radius of the Cyg~OB2 core (Sect.~\ref{sec:birth}), treating $r_\mathrm{eff}$ as a half-number radius. Given the present-day angular offset from the cluster centre, $\vec{x}_0$, and the relative proper motion, $\vec{\mu}_\mathrm{rel}$, the offset $t$ ago is
$
\vec{x}(t) = \vec{x}_0 - \vec{\mu}_\mathrm{rel}\,t.
$
The likelihood of the present-day offset given a flight time is then
\begin{equation}
p(\vec{x}_0\mid t) =
\int
\mathcal{N}_2\left(
\vec{x}_0-\vec{\mu}_\mathrm{rel}t;
\vec{0},\sigma^2\mathbf{I}
\right)
p(\vec{\mu}_\mathrm{rel})\,
\mathrm{d}\vec{\mu}_\mathrm{rel},
\end{equation}
where $p(\vec{\mu}_\mathrm{rel})$ is the distribution of the relative proper motion, which combines the posterior of the binary with the mean motion of the cluster members, its uncertainty and the intrinsic dispersion of the members. In practice, we evaluated this integral by averaging over posterior samples of $\vec{\mu}_\mathrm{rel}$. Adopting a uniform prior on the flight time between 0 and 2\,Myr, we obtained the flight-time posterior. Its width reflects both the size of the birth region and the uncertainty in the relative proper motion.

The resulting flight times are $\tau_\mathrm{kin} {=} 0.29^{+0.17}_{-0.16}$\,Myr for LS~2883 and $\tau_\mathrm{kin} {=}0.21^{+0.13}_{-0.12}$\,Myr for MT91~213. Both are consistent with the characteristic ages of the pulsars, $\tau_c{=}P/(2\dot{P})$, which are $0.332$\,Myr for \psrA\ \citep{Shannon2014} and $0.195$\,Myr for \psrB\ (from the spin parameters of \citealt{Luo2026}). This agreement supports the proposed birth regions and suggests that the characteristic ages are reasonable estimates of the true ages, although both flight times are uncertain by about 60\%.

The characteristic age equals the true age only if the initial spin period $P_0$ is much shorter than the present period $P$. For magnetic-dipole braking with a constant field (braking index $n{=}3$; \citealt{Shapiro_Teukolsky1983}), the true age is \citep{Noutsos2013}
\begin{equation}
\tau_\mathrm{true} = \tau_c\left[1-\left(\frac{P_0}{P}\right)^2\right].
\end{equation}
Using the flight-time posterior as an independent age constraint, restricted to its samples with $t < \tau_c$ (fractions $0.60$ and $0.45$), we inferred initial spin periods of $30$ ($17$--$40$)\,ms for \psrA\ and $88$ ($48$--$122$)\,ms for \psrB. A braking index different from 3 \citep{Noutsos2013} or a decaying field would change these values, which are therefore indicative only.

\section{Discussion}
\label{sec:discussion}

Both binaries consist of a Be star and a young NS in a wide, eccentric orbit. In the standard picture of massive-binary evolution and NS formation \citep[e.g.][]{Pols1991,ShaoLi2014,Reig2011,Tauris2017}, the NS progenitor was initially the more massive star and transferred mass to its companion through Roche-lobe overflow. This stripped the progenitor's envelope and left a helium star, while the companion gained mass and angular momentum and was spun up to become a Be star (as observed in Be+subdwarf binaries; e.g. \citealt{Wang2021,Klement2024}). Tides during the mass transfer are expected to reduce the eccentricity, although exceptions are known \citep{MullerHorn2025,Pauli2022}. The supernova that formed the NS then changed the orbit through the mass loss and possibly a natal kick, leaving the eccentric orbit observed today. Below, we discuss the NS masses (Sect.~\ref{sec:nsmass}), compare the masses of the Be stars with earlier estimates (Sect.~\ref{sec:progenitor}), and test whether symmetric mass loss alone can explain the present-day orbits and motions (Sect.~\ref{sec:kick}).

\subsection{The pulsar masses in the context of known NSs and theoretical predictions}
\label{sec:nsmass}
\begin{figure*}
  \centering
  \includegraphics[width=\textwidth]{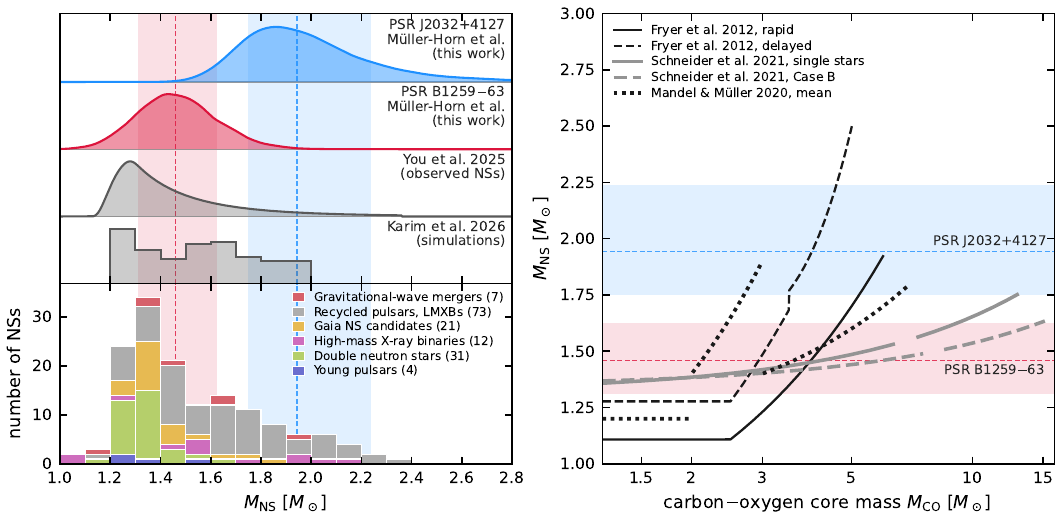}
  \caption{The inferred NS masses in the context of known NSs and literature prescriptions. Left, top: our posteriors, the birth-mass function inferred from observed NSs \citep{You2025}, and the one predicted by supernova simulations \citep{Karim2026}; each curve is scaled to its maximum. Left, bottom: measured NS masses \citep[compilation of][]{Karim2026}. Right: NS mass against carbon--oxygen core mass in remnant-mass prescriptions \citep{Fryer2012,Schneider2021,MandelMueller2020}. Coloured bands and dashed lines show our 68\% intervals and medians.}
  \label{fig:nsmass}
\end{figure*}

Both pulsars are young and non-recycled, so their present masses should closely reflect their birth masses. Compared with the birth-mass function inferred by \citet{You2025}, \psrA\ is typical, with $35\%$ of NSs born heavier than its median mass. The median mass of \psrB\ lies in the upper tail of this function, with only $5\%$ of NSs born heavier. Its posterior is broad, but 95\% of it lies above $1.65\,\msun$, a mass exceeded by only $16\%$ of NSs at birth. This lower bound changed little under the alternative priors we tested (Appendix~\ref{app:variants}), but it is conditional on the timing solution of \citet{Luo2026} (Appendix~\ref{app:timing_variants}). Thus, \psrB\ is likely to be more massive than most NSs at birth, although its posterior also allows a mass in the upper part of the distribution rather than its extreme tail.

Among the young radio pulsars with dynamical mass measurements compiled by \citet{Karim2026}, \psrB\ has the highest median mass. The mass of the next-heaviest object, PSR~J0045$-$7319 ($1.58 \pm 0.34\,\msun$; \citealt{ThorsettChakrabarty1999}), is nevertheless consistent with it within its larger uncertainty. The supernova simulations of \citet{Karim2026} predict a flatter birth-mass function, with a second maximum at 1.5--1.7\,$\msun$ and no NSs above 2.0\,$\msun$; a fraction $0.41$ of the \psrB\ posterior lies above this limit.

The remnant-mass prescriptions of \citet{Fryer2012}, \citet{MandelMueller2020} and \citet{Schneider2021} (Fig.~\ref{fig:nsmass}, right) associate the mass of \psrB\ with a relatively massive carbon--oxygen core and thus point to a relatively massive progenitor. However, the inferred core mass, and especially the corresponding initial progenitor mass, varies substantially between prescriptions and the Case-B stripped-star models of \citet{Schneider2021} do not produce NSs this massive at all. Furthermore, The lower end of the NS-mass posterior still allows less massive cores. For \psrA, the prescriptions give carbon--oxygen core masses of approximately 2--5\,$\msun$. Appendix~\ref{app:remnant} lists the expected core and initial masses for each prescription.

\subsection{The Be stars and the progenitors}
\label{sec:progenitor}

The dynamical masses of the Be stars can be compared with previous estimates based on their spectral types and spectroscopic analyses. Such estimates are difficult because rapid rotation causes the effective temperature and surface gravity to vary across the stellar surface, while the circumstellar disc contributes continuum emission that veils the photosphere, and line emission that can fill in photospheric lines \citep[e.g.][]{Fremat2005,Rubio2023}.

For \starA, our dynamical mass of $14.4^{+1.3}_{-1.2}\,\msun$ is below the rotation-corrected estimate of $26.6^{+23.5}_{-10.5}\,\msun$ by \citet{Negueruela2011}, which corresponds to about $31\,\msun$ for their equivalent non-rotating star. Their alternative estimate from surface gravity and radius, $21.3^{+22.0}_{-9.0}\,\msun$, is consistent with ours within its large uncertainty. \citet{Moldon2026} discuss how rotation, gravity darkening and continuum emission from the disc affect the spectroscopic mass estimate; they also show that the dynamical mass is consistent with the O9.5\,V spectral type and lies near the low-mass end of late-O dwarfs.
We refer readers to \citet{Moldon2026} for a fuller discussion, including possible effects of past mass transfer.
For \starB, our dynamical mass of $16.6^{+4.3}_{-2.6}\,\msun$ agrees with earlier estimates. The star was classified as B0\,V \citep{Kiminki2007,Wright2015} or B0--B0.2\,V \citep{Coe2019}. Published mass estimates range from $13.1$ to $17.5\,\msun$ \citep{Kiminki2007,Wright2015,Ghoreyshi2024}, including $14.5^{+0.2}_{-4.6}\,\msun$ from rotating evolutionary models \citep{Wright2015}.

Our results also provide constraints on the progenitors. The ages of the birth regions, combined with the kinematic flight times, constrain how long the progenitors evolved before the supernova and hence their initial masses. The NS masses and the post-supernova orbits and motions add constraints on the explosions and mass loss (Sects.~\ref{sec:nsmass} and~\ref{sec:kick}). The present-day Be-star masses provide an additional constraint on how much mass the companions accreted during the preceding binary interaction. In the standard mass-transfer scenario, the NS progenitor was initially more massive than the star that became the Be star \citep{Pols1991,ShaoLi2014}. If mass transfer was largely non-conservative, the Be star's initial mass would have been close to its present mass, requiring the progenitor's initial mass to exceed roughly $14$ and $17\,\msun$ in the two systems. More efficient accretion would lower this minimum initial mass. Combining the Be-star masses with estimates of the progenitor's initial and pre-supernova masses would therefore constrain the fraction of transferred material retained by the companions. For comparison, population synthesis of SMC Be X-ray binaries suggests that companions typically accrete at least about $30$ per cent of the mass lost by the NS progenitor, assuming stable mass transfer \citep{Vinciguerra2020}. We defer a quantitative reconstruction to a subsequent paper, using binary-evolution models that follow both stars through mass transfer and the supernova and allow for eccentric pre-supernova orbits.

\subsection{The supernova and the kick}
\label{sec:kick}

With the masses, orbits, birth regions and projected motions constrained, we tested whether the simplest supernova scenario could explain the present-day properties of either binary. We did not attempt a full reconstruction of the natal kicks; instead, we considered a symmetric explosion without a natal kick, assuming a circular orbit before the supernova.

In this case, the only recoil arises from the sudden, symmetric mass loss (the Blaauw kick; \citealt{Blaauw1961}), and the post-supernova eccentricity is set by the mass lost from the system:
\begin{equation}
    e = \frac{\Delta M}{\Mns + \Mstar}
    \quad \longrightarrow \quad
    \Delta M = e\,(\Mns + \Mstar).
\end{equation}

Using the measured eccentricities and component masses, this gives expected mass losses of $\Delta M \approx 13.8\,\msun$ and $18.2\,\msun$ for \starA\ and \starB, respectively. These imply pre-supernova masses of the exploding stars of $\Mone = \Mns + \Delta M \approx 15.3\,\msun$ and $20.1\,\msun$. These values are much higher than the pre-supernova masses of approximately $2.5$--$5.6\,\msun$ associated with common Type Ib/c supernovae in the stripped-helium-star models of \citet{Ertl2020}. Moreover, in their calculations, stars with pre-supernova masses above about $12\,\msun$ form black holes rather than NSs.
The fractions of the pre-supernova binary mass lost in the explosions would have been $\Delta M/(\Mone+\Mstar) \approx 0.47$ and $0.49$, respectively. Both are close to the limit of 0.5 above which instantaneous symmetric mass loss unbinds a binary that was initially on a circular orbit \citep{Hills1983}.

Without a natal kick, the explosion would have had to occur at the periastron of the present-day orbit, and the binary's recoil would have been directed along the companion's orbital velocity at that point \citep[e.g.][]{Kalogera1996}. For LS~2883, this predicts a sky-plane recoil velocity of $74\,\kms$ at a position angle of $147\degr$, compared with the measured $30.6^{+1.1}_{-1.0}\,\kms$ at $284\degr$. For MT91~213, the predicted recoil is $70\,\kms$ at $42\degr$, compared with the measured $30.0^{+0.9}_{-0.9}\,\kms$ at $354\degr$. The predicted speeds are more than twice the measured values, and the directions differ by about 137\degr\ and 48\degr, respectively. Including the line-of-sight velocities derived from the emission lines (Appendix~\ref{app:rv}) does not change this. For LS~2883, the predicted line-of-sight component ($+30\,\kms$) agrees with the measured $+24.0^{+5.0}_{-4.9}\,\kms$, but the predicted 3D recoil speed of $\approx 80\,\kms$ is still about twice the measured 3D velocity of $39.0^{+3.3}_{-3.0}\,\kms$; for MT91~213, it is almost three times as large ($\approx 93$ vs $32.6^{+7.2}_{-2.4}\,\kms$). Under our assumptions, a symmetric explosion without a natal kick is therefore inconsistent with the measured motions of both binaries.

This test depends most strongly on the assumption of a circular pre-supernova orbit. Tides are expected to circularise the orbit before and during mass transfer, but some Be+sdO, O+WR and B+stripped-star binaries, which may be progenitor analogues of Be X-ray binaries, have significant eccentricities \citep{Disberg2026}. For an eccentric pre-supernova orbit, the present-day eccentricity no longer fixes the mass loss, the explosion need not occur at periastron, and the predicted recoil changes in both speed and direction. Our comparison also relies on the proposed birth regions. We therefore conclude only that symmetric mass loss from a circular pre-supernova orbit cannot explain the measured projected motions. A full reconstruction that allows eccentric pre-supernova orbits is needed to determine the natal kicks and will be the topic of a separate paper.

\section{Conclusions}
\label{sec:conclusions}

We combined \textit{Gaia} DR4 epoch astrometry with pulsar timing measurements to determine the dynamical masses of the young NSs in the Be-star binaries \psrA/\starA\ and \psrB/\starB. We also used the DR4 kinematics of the binaries and their proposed birth regions to investigate their formation histories.

For \psrA, the combination of \textit{Gaia} and VLBI astrometry and the timing solution of \citet{Shannon2014} gives $\Mns = 1.46^{+0.16}_{-0.15}\,\msun$ and $\Mstar = 14.4^{+1.3}_{-1.2}\,\msun$. For \psrB, the \textit{Gaia} photocentre orbit around the 2017 periastron constrains the orbital inclination and yields $\Mns = 1.94^{+0.29}_{-0.19}\,\msun$ and $\Mstar = 16.6^{+4.3}_{-2.6}\,\msun$. These masses are robust to the choice of priors. Those of \psrA\ rely on the DR4 parallax zero-point calibration, and those of \psrB\ on the timing solution of \citet{Luo2026}.
\psrB\ is probably heavier than most NSs at birth. Its
median mass lies in the massive tail of the NS birth-mass distribution inferred by \citet{You2025}, and 95\% of its posterior lies above 1.65\,$\msun$.

Tracing the binaries back in time relative to nearby young clusters points to birth regions in the open cluster UBC~525 for \starA\ and in the core of Cyg~OB2 for \starB, with kinematic flight times of $0.29^{+0.17}_{-0.16}$ and $0.21^{+0.13}_{-0.12}$\,Myr, respectively. Both systems have projected velocities of approximately $30\,\kms$ relative to their proposed birth regions. Their flight times are consistent with the pulsars' characteristic spin-down ages and thus with these associations.

For circular pre-supernova orbits, symmetric mass loss alone predicts recoil velocities that do not match the measured projected motions of either binary relative to its proposed birth region, so a natal kick would be required. Eccentric pre-supernova orbits, as suggested for some candidate progenitor analogues \citep{Disberg2026}, could change this conclusion.
Together, the dynamical masses, orbital parameters, and kinematic constraints provide the basis for a full reconstruction of the progenitor systems and their supernovae, including the progenitor masses, the mass-transfer histories, the mass lost in the explosions, and the natal kicks.

Looking ahead, \textit{Gaia} DR5 will nearly double the time baseline, but the two systems will profit differently. For \psrB, \textit{Gaia} measures the inclination from the shape of the photocentre orbit, and the longer arc after the 2017 periastron will constrain it, and hence both masses, considerably better. VLBI astrometry of \psrB\ would measure the size of the pulsar's orbit and test the inclination independently. For \psrA, the inclination follows from the size of the pulsar's orbit along the line of sight (timing) and on the sky (VLBI), which requires the distance. DR5 will therefore mainly improve $\Mns$, and only if the parallax zero point is calibrated to a few $\mu$as, while further VLBI epochs would tighten $\Mstar$. The method can also be applied to other pulsars with optical companions and to high-mass X-ray binaries \citep{TomsickMuterspaugh2010}, but for orbits seen close to face-on, the shape of the astrometric orbit constrains $\sin i$ only weakly. X~Per is an example: our fit of its DR4 epoch astrometry (not shown) detects the orbit, but at $i \approx 154\degr$ its masses remain only loosely constrained.
Such systems need a second measurement of the size of the same orbit, such as VLBI astrometry of the compact object or the companion's RV amplitude to a few per cent, or an independent measurement of the inclination.

\begin{acknowledgements}
J.M.-H., S.S., and H.-W.R. acknowledge support from the European Research Council for the ERC Advanced Grant [101054731].
This work has made use of data from the European Space Agency (ESA) mission \textit{Gaia}
(\url{https://www.cosmos.esa.int/gaia}), processed by the \textit{Gaia} Data Processing and Analysis Consortium (DPAC,
\url{https://www.cosmos.esa.int/web/gaia/dpac/consortium}). Funding for the DPAC has been provided by national
institutions, in particular the institutions participating in the \textit{Gaia} Multilateral Agreement. This research
has made use of the VizieR catalogue access tool, CDS, Strasbourg, France. Software: \texttt{numpy}
\citep{Harris2020}, \texttt{scipy} \citep{Virtanen2020}, \texttt{astropy} \citep{Astropy2022}, \texttt{matplotlib}
\citep{Hunter2007}, \texttt{emcee} \citep{ForemanMackey2013}, \texttt{corner} \citep{ForemanMackey2016},
\texttt{pandas} \citep{McKinney2010}, \texttt{orblet} \citep{Shahaf_orblet_2026}, \texttt{gaia-io} \citep{Shahaf_gaia-io_2026}, \texttt{The Spectra Pointer} \citep{SpectraPointer}.
\end{acknowledgements}

\bibliographystyle{aa}
\bibliography{refs}

\appendix

\section{The detailed model}
\label{app:model}
\label{app:jacobian}

\subsection{The orbit}
\label{app:orbit}

The timing elements fix the position of the star along its orbit. Kepler's equation gives the eccentric anomaly $E$ at time $t$, and with it the position in the orbital plane in units of the semi-major axis,
\begin{equation}
\begin{gathered}
  E - e\sin E = 2\pi\,(t - T_\mathrm{peri})/P_\mathrm{orb}, \\
  X = \cos E - e, \qquad Y = \sqrt{1 - e^2}\,\sin E ,
\end{gathered}
\label{eq:xy}
\end{equation}
where $X$ points from the barycentre towards periastron and $Y$ perpendicular to it, in the direction of motion. The star is always opposite the pulsar, so its argument of periastron is $\omega_\star = \omega_\mathrm{NS} + 180\degr$, and the longitude of the ascending node $\Omega$ is the same for both. Rotating the orbital plane onto the sky gives the path of the star in units of $a_0$,
\begin{equation}
  \boldsymbol u(t) = \frac{1}{a_0}
  \begin{pmatrix} B & G\\ A & F\end{pmatrix}
  \begin{pmatrix} X\\ Y\end{pmatrix},
  \label{eq:sky}
\end{equation}
with the Thiele--Innes constants \citep[e.g.][]{Arenou2023}
\begin{equation}
\begin{aligned}
  A &= a_0\,(\cos\omega_\star\cos\Omega - \sin\omega_\star\sin\Omega\cos i),\\
  B &= a_0\,(\cos\omega_\star\sin\Omega + \sin\omega_\star\cos\Omega\cos i),\\
  F &= -a_0\,(\sin\omega_\star\cos\Omega + \cos\omega_\star\sin\Omega\cos i),\\
  G &= -a_0\,(\sin\omega_\star\sin\Omega - \cos\omega_\star\cos\Omega\cos i).
\end{aligned}
\label{eq:ti}
\end{equation}
With the timing elements fixed, $X$ and $Y$ are the same for all parameter values. The masses, $\Omega$ and $\plx$ set only the size and the orientation of the orbit on the sky. The secular changes of $\omega_\mathrm{NS}$ and $x$ of \psrA\ (Table~\ref{tab:inputs}) amount to $0.001\degr$ and a relative $7\times10^{-6}$ between the timing reference epoch and DR4, and we neglected them. For given masses, the timing determines $\sin i$, and the astrometry distinguishes $i$ from $180\degr - i$ through the sense of motion on the sky.

\subsection{The AL and VLBI models in components}
\label{app:components}

\begin{figure*}[ht]
  \centering
  \includegraphics[width=0.85\textwidth]{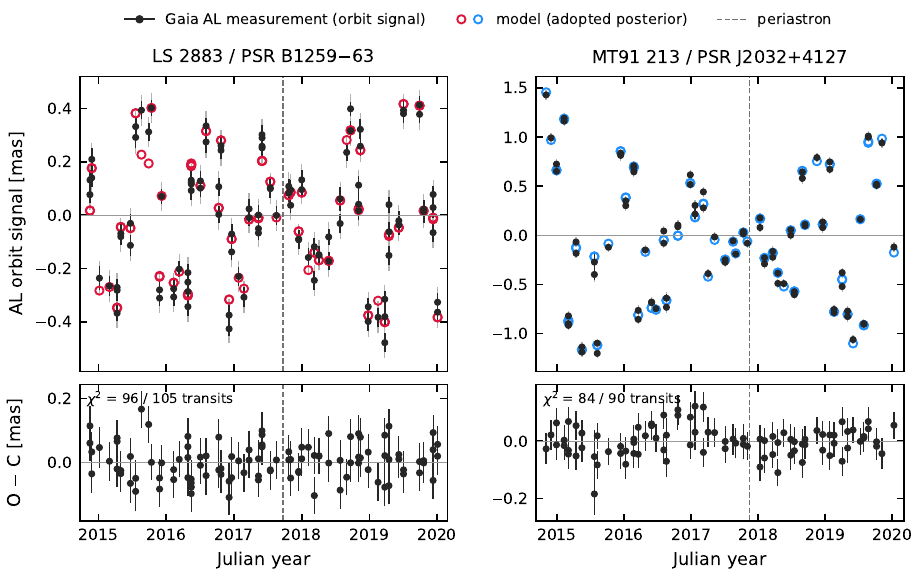}
  \caption{\textit{Gaia} DR4 AL orbit signal (data minus the fitted position, proper motion and parallax signal; black) and the model of the adopted fit (open circles), against time; the dashed line marks periastron. Lower panels show residuals.
           }
  \label{fig:al}
\end{figure*}

Writing out Eq.~(\ref{eq:al}) with $\boldsymbol s_k = (\sin\psi_k, \cos\psi_k)$ gives
\begin{align}
  w_k = {}& \boldsymbol b_k^\mathsf{T}\boldsymbol\beta + (\plx + Z)\,f_{\plx,k} \nonumber\\
          &+ (B X_k + G Y_k)\sin\psi_k + (A X_k + F Y_k)\cos\psi_k + \epsilon_k ,
  \label{eq:al_full}
\end{align}
with $\boldsymbol\beta = (\Delta\alpha_{*0}, \Delta\delta_0, \mu_{\alpha*}, \mu_\delta)$ and $\boldsymbol b_k = (\sin\psi_k, \cos\psi_k, \Delta t_k\sin\psi_k, \Delta t_k\cos\psi_k)$. For \psrA, $\boldsymbol\beta$ also contains the frame offset $\boldsymbol r_\mathrm{F} = (\Delta\alpha_{*\mathrm{F}}, \Delta\delta_\mathrm{F})$, which enters only the VLBI positions (Eq.~\ref{eq:vlbi}), with zero entries in $\boldsymbol b_k$. The orbital term of the pulsar is $-\alpha\,\boldsymbol u(t)$, that is $-(\alpha/a_0)$ times the matrix product of Eq.~(\ref{eq:sky}). Figure~\ref{fig:al} shows the AL orbital signal after subtracting the fitted barycentric position, proper motion and parallax, together with the model and residuals.

\subsection{The orientation prior}
\label{app:orientation}
At fixed masses, Eq.~(\ref{eq:inclination}) gives $x = (\apsr/c)\sin i$, so
$|\partial x/\partial\cos i| = (\apsr/c)\,|\cos i|/\sin i$. An isotropic orientation, $p(\cos i) = 1$ on the adopted
branch ($-1 < \cos i < 0$), becomes
\begin{equation}
  p(x\,|\,\Mstar, \Mns) = \left|\frac{\partial\cos i}{\partial x}\right| = \frac{c\,\sin i}{\apsr\,|\cos i|}
                       = \frac{\sin^2 i}{x\,|\cos i|}
\end{equation}
for $0 < x < \apsr/c$.
With $x$ held fixed, we kept the factor, as the limit of a narrow timing likelihood. Without it, a prior flat in the masses would imply a non-isotropic distribution of orbital planes. Masses for which $\apsr < x c$ have zero prior density; they form the grey regions in Fig.~\ref{fig:massmass}.

\begin{figure*}
  \centering
  \includegraphics[width=0.9\textwidth]{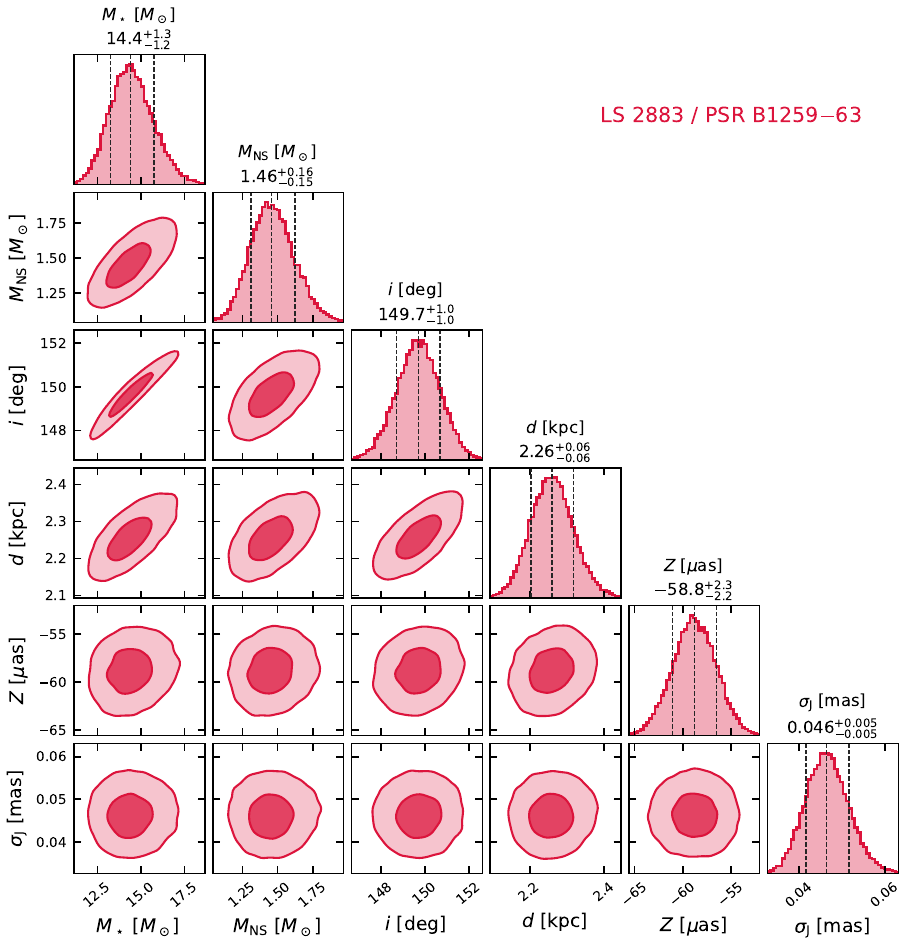}
  \caption{Corner plot of the posterior PDF for LS~2883 / \psrA\ (based on \textit{Gaia} DR4 epoch astrometry, the pulsar timing solution of \citealt{Shannon2014}, and VLBI astrometry of \citealt{MillerJones2018}). Dashed lines in the marginal histograms indicate the median and the 16th and 84th percentiles.}
  \label{fig:corner_ls}
\end{figure*}

\begin{figure*}
  \centering
  \includegraphics[width=0.9\textwidth]{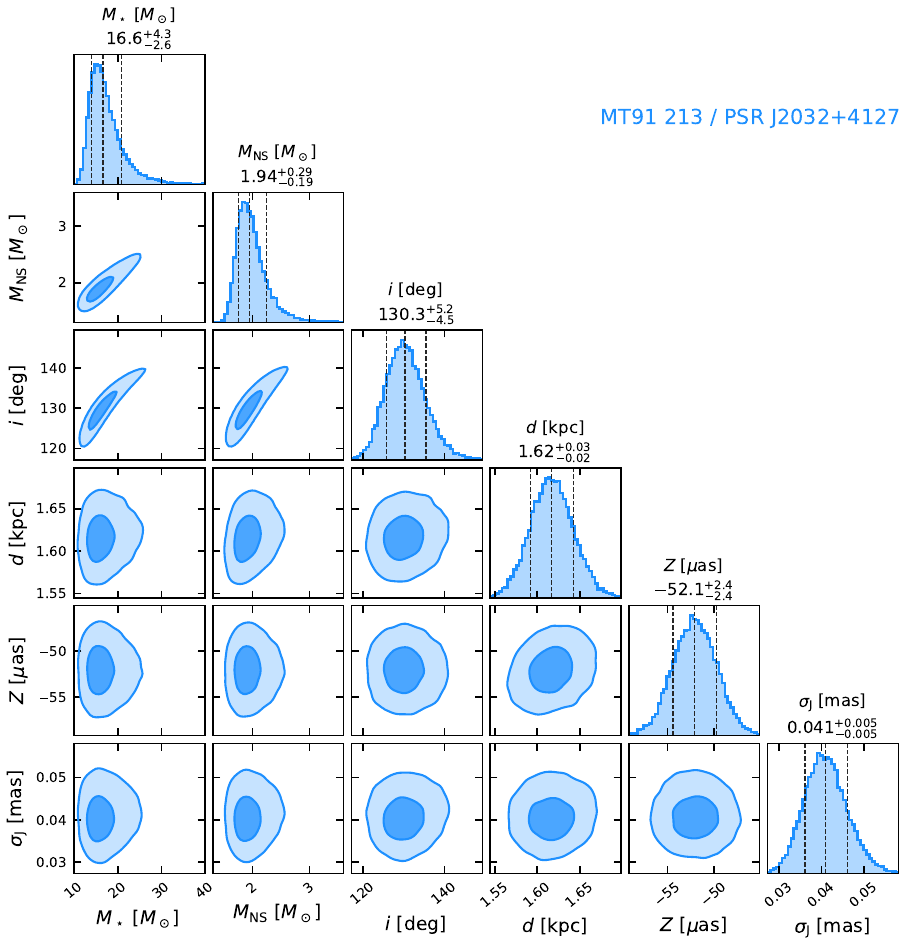}
  \caption{Corner plot of the posterior PDF for MT91~213 / \psrB\ (based on \textit{Gaia} DR4 epoch astrometry and the timing solution of \citealt{Luo2026}). Dashed lines in the marginal histograms indicate the median and the 16th and 84th percentiles.}
  \label{fig:corner_mt}
\end{figure*}

\section{Robustness tests}
\label{app:variants}

We tested the sensitivity of our results to the adopted priors, parallax zero-point calibration, and input data.
The marginal posterior distributions for the adopted fits are shown in Figs.~\ref{fig:corner_ls} and \ref{fig:corner_mt}.

\subsection{Astrometry-only orbital solutions}
\label{app:blind}

\begin{figure*}
  \centering
  \includegraphics[width=0.95\textwidth]{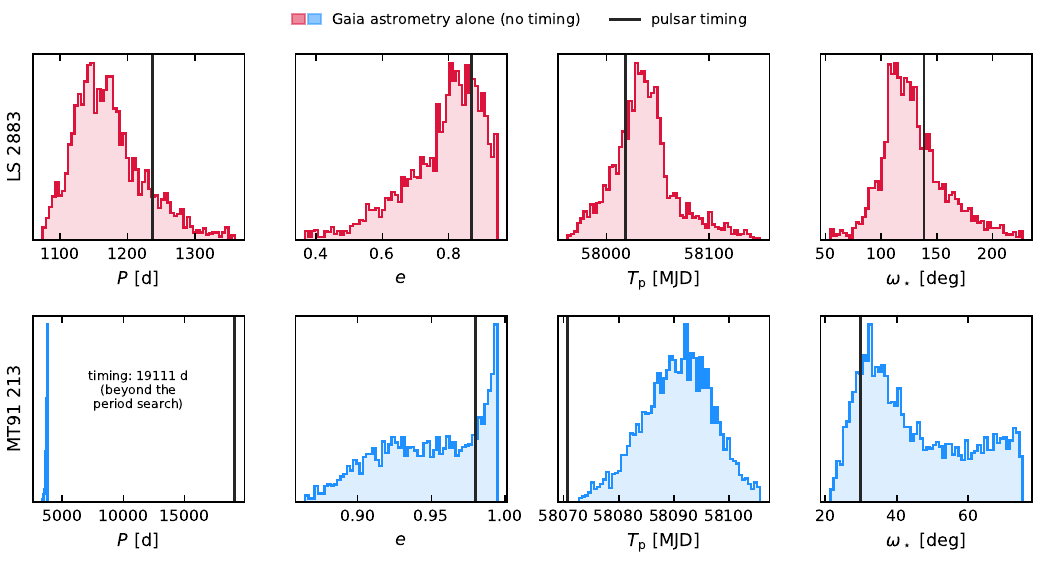}
  \caption{Orbital elements from the \textit{Gaia} astrometry alone (histograms) against the timing elements (black lines, with their $1\sigma$ bands). For MT91~213 the period lies beyond the search range, but the periastron is partially constrained.}
  \label{fig:blind}
\end{figure*}

As a test of the constraining power of the \textit{Gaia} astrometry, we fitted the AL data of each star with a Keplerian photocentre orbit, without using any timing information. The resulting posterior distributions of the orbital parameters are shown in Fig.~\ref{fig:blind}, together with the values measured from pulse timing.

For LS~2883, the astrometry-only solution is consistent with the timing solution, although the posterior distributions are broad and the uncertainties are several orders of magnitude larger than those from timing. For MT91~213, the orbital period is about ten times longer than the \textit{Gaia} DR4 observing baseline and exceeds our upper search limit. The orbit therefore cannot be recovered from the \textit{Gaia} data alone, although the acceleration is detected.

\subsection{Alternative priors and parallax constraints}

\begin{figure*}[h]
  \centering
  \includegraphics[width=0.95\textwidth]{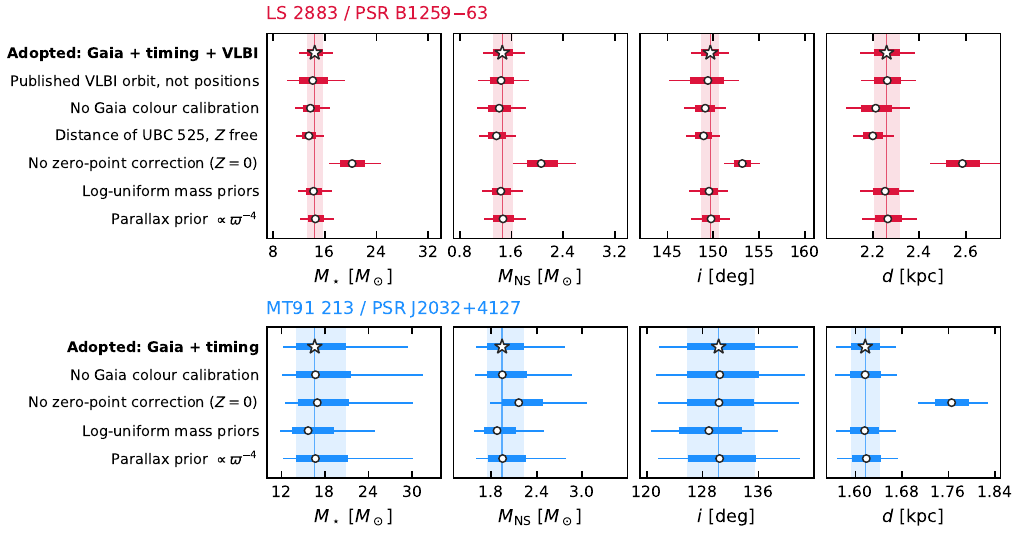}
  \caption{Posterior medians with 68\% (thick) and 95\% (thin) intervals of $\Mstar$, $\Mns$, $i$ and $d$ when one assumption of the adopted fit is changed. We tested fitting the \textit{Gaia} data without the colour correction, and we ran a fit without a parallax zero-point correction, that is, $Z$ fixed at 0 instead of $Z\sim \mathcal{N}(\Zg, \sigma_Z)$. We tested log-uniform mass priors instead of uniform distributions over the same ranges. We also tried a uniform spatial-density prior ($\propto \varpi^{-4}$) instead of the adopted flat parallax prior.
  For \starA\ we tested fitting the published VLBI values of $\plx$, $\Omega$, and $\alpha$ instead of the positions and using the parallax of UBC~525 instead of the prior on $Z$. With the exception of the $Z{=}0$ fit, the results show no strong prior dependence.}
  \label{fig:robust}
\end{figure*}

\subsubsection{LS~2883}

The inferred masses are relatively insensitive to the choice of mass prior. Using log-uniform instead of uniform mass priors gives $\Mns = 1.44\,\msun$. Adopting a uniform spatial-density prior instead of a flat parallax prior gives $1.47\,\msun$ (Fig.~\ref{fig:robust}).
Since $
\Mtot = {(a_0+\alpha)^3}/{\plx^3 P_\mathrm{orb}^2}$, the mass uncertainties are set by the orbit size and the parallax, which the joint fit measures to 2.5\%. Without the colour correction of the \textit{Gaia} data, the masses are 4\% lower, $\Mstar = 13.8^{+1.4}_{-1.2}\,\msun$ and $\Mns = 1.41^{+0.19}_{-0.17}\,\msun$, and the AL jitter increases from 0.046 to 0.063\,mas.

\begin{figure}[t]
  \centering
  \includegraphics[width=\columnwidth]{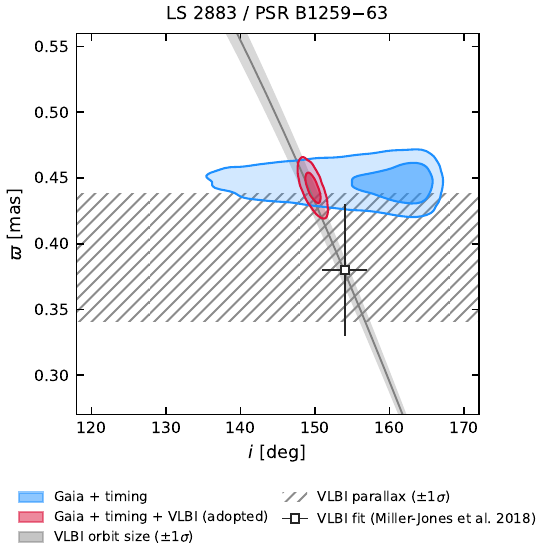}
  \caption{Constraints on the inclination and parallax of LS~2883. 68\% and 95\% contours are shown as inferred from \textit{Gaia} and timing (blue) and including the VLBI positions (red, adopted). The orbit size and the parallax ($\pm1\sigma$) measured from the VLBI positions and timing alone are indicated with the grey band and hatched area. The VLBI orbit size ties parallax and inclination together via $\plx = \alpha\sin i/(x c)$. The square marker shows the VLBI fit of \citet{MillerJones2018}.}
  \label{fig:plx_inc}
\end{figure}

The orbital fit constrains $\plx + Z = 0.384 \pm 0.011$\,mas, consistent with the uncorrected DR4 parallax ($0.386 \pm 0.010$\,mas). The adopted distance is effectively determined by the corrected \textit{Gaia} parallax, $0.443^{+0.011}_{-0.011}$\,mas, which is $1.1\sigma$ above the VLBI-only value ($0.389^{+0.049}_{-0.049}$\,mas, see Fig.~\ref{fig:plx_inc}), and the inferred masses rely on the DR4 zero-point calibration; without a zero-point correction ($Z = 0$), $\Mstar = 20.2$ and $\Mns = 2.06\,\msun$. As an independent check, the mean corrected DR4 parallax of the 85 members of UBC~525, the birth cluster identified in Sect.~\ref{sec:birth}, is $0.4576 \pm 0.0011$\,mas, consistent with our value at the $1.3\sigma$ level. If we use this parallax instead of the prior on $Z$, we find $\Mstar = 13.5^{+1.1}_{-1.0}\,\msun$, $\Mns = 1.37^{+0.14}_{-0.14}\,\msun$, and $Z = -0.067 \pm 0.014$\,mas, in agreement with $\Zg$.

\subsubsection{MT91~213}

The inferred NS mass depends only weakly on the adopted mass prior. Log-uniform mass priors give $\Mns = 1.88\,\msun$, while a uniform spatial-density prior gives $1.95\,\msun$ (Fig.~\ref{fig:robust}).
The inferred inclination of $\sim 130\degr$ is also consistent with the range derived by \citet{Luo2026}. Their values of $55.1$--$47.1\degr$, based on $\Mstar = 13.1$--$17.5\,\msun$ and an assumed $\Mns = 1.4\,\msun$, correspond to $124.9$--$132.9\degr$ on our inclination branch. Our result is obtained without imposing assumptions on either mass.

\subsection{Dependence on the timing solution of MT91~213}
\label{app:timing_variants}
For MT91~213, the inferred masses depend on the adopted timing solution. The three timing models of \citet{Ho2017}, from observations before the 2017 periastron, fix $P_\mathrm{orb}$ at 16\,000, 17\,000 and 17\,670\,d and give $x = 7138$, 9022 and $16\,335 \pm 3737$\,lt-s. Relative to the solution of \citet{Luo2026}, models 1 and 2 fit the \textit{Gaia} and timing data substantially worse,
and all three models imply implausible masses.
We adopted the solution of \citet{Luo2026} because it includes timing observations through and after the periastron passage, and our mass constraints for MT91~213 are conditional on this choice.

\section{Line-of-sight velocities and 3D motion}
\label{app:rv}

\textit{Gaia} DR4 provides epoch RVS spectra (846--870\,nm, $R \approx 11\,500$; \citealt{Blomme+2026}) for both stars, with 16 epochs for LS~2883 and 28 for MT91~213. \textit{Gaia}'s epoch RVs are flagged as invalid for all epochs. We therefore used only the two sky-plane components of the stellar motions for the orbital fits and the traceback analysis (Sect.~\ref{sec:birth}). Here, we attempted to measure the systemic velocities $\gamma$ from the \textit{Gaia} DR4 RVS spectra and archival optical spectra, and tested whether they could provide additional constraints on the binaries' 3D motions.

\begin{figure*}
  \centering
  \includegraphics[width=\textwidth]{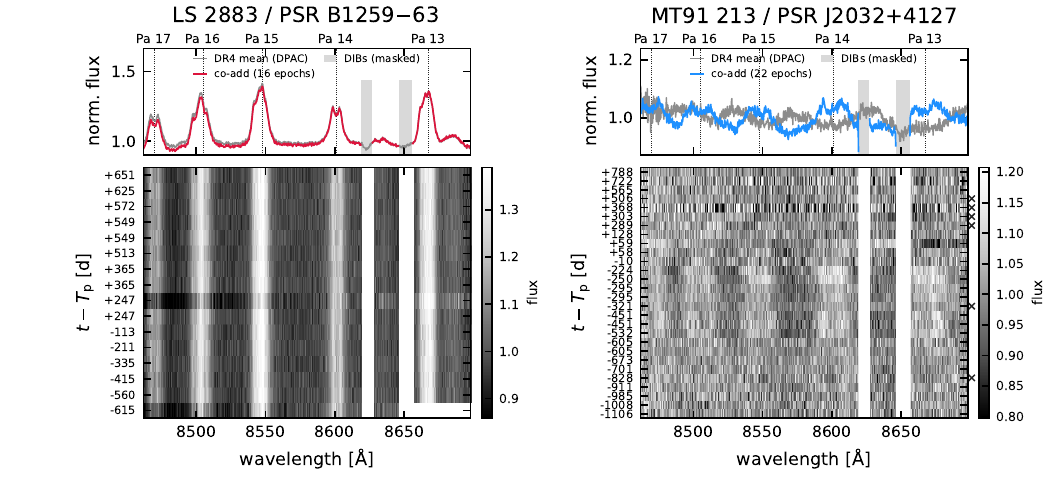}
  \caption{\textit{Gaia} DR4 RVS spectra of \starA\ (left) and \starB\ (right). Top: the DR4 mean RVS spectrum (grey) and our co-add of the epoch spectra in the frame of the binary's centre of mass (colour). Dotted lines mark the Paschen lines. Grey bands mark the diffuse interstellar bands (DIBs) masked in the co-add. Bottom: the epoch spectra sorted by time since periastron. Crosses mark the epochs that are not co-added.
  }
  \label{fig:trailed}
\end{figure*}

The individual epochs contain little orbital RV signal. For LS~2883, none of the epochs falls within 110\,d of periastron, and the RV predicted by the orbital solution changes by only $\sim 2.3\,\kms$ across the observations. For MT91~213, periastron falls within a 69\,d gap between two epochs. We therefore did not attempt to measure epoch RVs or fit an independent RV orbit. Instead, we shifted each epoch by the orbital velocity predicted for the Be star and co-added the spectra in the binary centre-of-mass frame. The resulting co-added and trailed spectra are shown in Fig.~\ref{fig:trailed}. We also retrieved a FEROS spectrum of \starA\ from the ESO archive\footnote{2009, PID \texttt{082.D-0136(A)}, PI C. Evans} ($R \approx 48\,000$; \citealt{Kaufer1999}) and three HERMES spectra of \starB\ from 2016 and 2017, each co-added from two exposures of the same night
($R \approx 85\,000$; \citealt{Raskin2011}).

Ideally, we would measure $\gamma$ from photospheric lines of the Be stars. However, the strongest lines in these spectra, including the hydrogen Balmer and Paschen lines and the He\,{\sc i} lines, are filled in or dominated by emission from the circumstellar decretion discs. We therefore measured the RVs from emission lines, fitting a linear continuum and two Gaussians to each line and using the mean of the two Gaussian centres to determine the Doppler shift relative to the rest wavelength.
The quoted uncertainty is the larger of the formal fit error and a jackknife error over the epochs. We note that disc asymmetries or other perturbations can shift the emission-line centres and introduce systematic uncertainties that are not captured by the formal errors \citep{Panoglou2016,Rubio2025,Janssens2025}.

\begin{figure*}
  \centering
  \includegraphics[width=\textwidth]{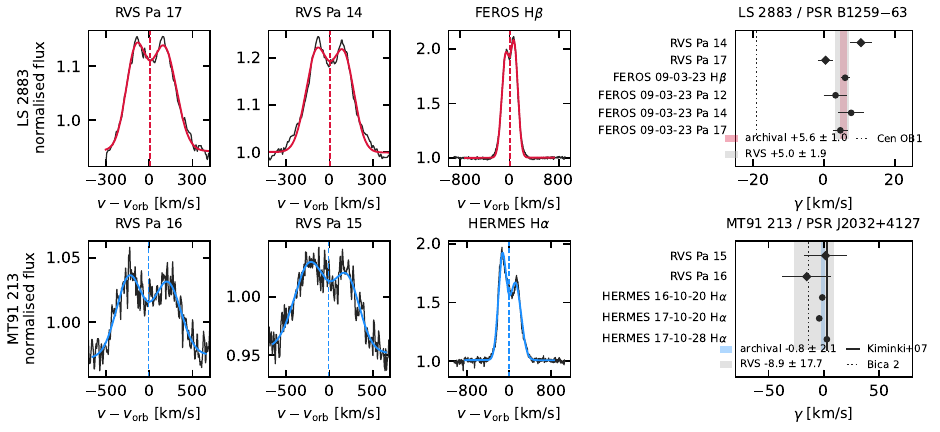}
  \caption{Systemic line-of-sight velocities $\gamma$ measured from the double-peaked emission lines of \starA\ (top) and \starB\ (bottom). Left: observed line profiles (black) with the fitted double-Gaussian models (colour) and their centres (dashed). Shown are the co-added \textit{Gaia} RVS spectra and the archival FEROS/HERMES spectra. Right: $\gamma$ of the individual lines used, from the \textit{Gaia} RVS Paschen lines (diamonds) and the archival hydrogen lines (circles) compared to the joint RVS fit (shaded grey) and the weighted mean of the archival lines (shaded colour). The solid line marks the systemic velocity of \starB\ from \citet{Kiminki2007} and the dotted line shows the mean RV of the birth regions (Cen~OB1 for \starA, Bica~2 for \starB).
  }
  \label{fig:emissionrv}
\end{figure*}

For LS~2883, the RVS Paschen lines
give $\gamma = +5.0 \pm 1.9\,\kms$, consistent with $\gamma = +5.6 \pm 1.0\,\kms$ obtained from the archival lines (Fig.~\ref{fig:emissionrv}). \citet{Negueruela2011} found the emission lines close to their rest wavelengths, and \citet{MillerJones2018} assumed a systemic velocity close to zero.
For MT91~213, Pa~15 and Pa~16 give $\gamma = -8.9 \pm 17.7\,\kms$. The emission is only a few per cent above the continuum, resulting in large uncertainties. From the archival spectra, we obtained $\gamma = -0.8 \pm 2.1\,\kms$, consistent with the RVS measurement and with the weighted mean of $+2.8\,\kms$ that \citet{Kiminki2007} obtained from ten spectra.

We used these systemic velocities to estimate the line-of-sight motion relative to each birth region, $\Delta V_r = \gamma - V_{r,\mathrm{cl}} - \epsilon_r$, where $V_{r,\mathrm{cl}}$ is the mean cluster RV and $\epsilon_r$ accounts for the progenitor's motion within the cluster. We estimated $\epsilon_r$ from the cluster velocity dispersion, following the treatment of the sky-plane motion in Sect.~\ref{sec:birth}. For UBC~525, no mean cluster RV is available. We therefore adopted that of Cen~OB1, $-19.0 \pm 2.6\,\kms$ \citep{MelnikDambis2020}, and added $3.7\,\kms$ in quadrature to account for the motion of UBC~525 within the association. This value was estimated from the difference between the proper motion of UBC~525 and that of the Cen~OB1 members, $5.2\,\kms$, as the expected size of one of its two components ($5.2/\sqrt{2}$). We thus obtained $V_{r,\mathrm{cl}} = -19.0 \pm 4.5\,\kms$. For Bica~2, we used the mean RV of its 12 members in \citet{Kiminki2007} that are not known or suspected binaries, $-13.7 \pm 1.6\,\kms$.

For LS~2883, the RVS measurement gives $\Delta V_r = +24.0^{+5.0}_{-4.9}\,\kms$. Combined with the sky-plane motion, this corresponds to a 3D velocity of $v_\mathrm{3D} = 39.0^{+3.3}_{-3.0}\,\kms$ relative to UBC~525, directed $+38\degr$ out of the plane of the sky (away from us). The line-of-sight component is a useful additional constraint on the system's motion, although its uncertainty is dominated by that of the cluster RV, for which we had to adopt the mean RV of Cen~OB1.
For MT91~213, the RVS measurement gives $\Delta V_r = +4.6^{+18.2}_{-17.6}\,\kms$ and $v_\mathrm{3D} = 32.6^{+7.2}_{-2.4}\,\kms$. The inferred line-of-sight motion is consistent with zero, but too uncertain to constrain the 3D motion.
The direction of motion could lie anywhere between $-23\degr$ and $+37\degr$ from the sky plane.

The inferred flight times are unchanged by including the line-of-sight velocities. The uncertainties in the binaries' distances relative to their birth regions are $\pm58$ and $\pm26$\,pc, respectively, much larger than the $\lesssim 10$\,pc displacement produced by their line-of-sight motion over 0.3 and 0.2\,Myr.

\section{NS masses and progenitor cores}
\label{app:remnant}
In the remnant-mass prescriptions (Fig.~\ref{fig:nsmass}, right), an NS in the 68\% interval of \psrB\ needs a carbon--oxygen core of 5--6\,$\msun$ \citep[rapid model of][]{Fryer2012}, 3.5--4.6\,$\msun$ (delayed model) or 2.7--7\,$\msun$ \citep[mean relation of][]{MandelMueller2020}; the models of \citet{Schneider2021} reach it only for single stars with very massive cores, and their Case-B stripped stars never do (maximum 1.63\,$\msun$). In the models of \citet{Schneider2021}, carbon--oxygen cores in these ranges form in single stars of initial mass 13--23\,$\msun$, and in stars stripped by Case-B mass transfer, as the progenitor of \psrB\ probably was, of 18--30\,$\msun$.

At the 95\% bound of 1.65\,$\msun$, the required cores are smaller, at least 4.8, 3.4 and 2.5\,$\msun$ in the three prescriptions (down to initial masses of 13 and 17\,$\msun$ for single and Case-B stripped stars), while the Case-B models of \citet{Schneider2021} still do not reach it (only a fraction of 0.04 of our posterior lies below their maximum). The NS mass thus favours a relatively massive progenitor, but given its uncertainty and the spread between the prescriptions it does not require one.
For \psrA, a similarly approximate scaling based on remnant-mass prescriptions suggests a progenitor carbon--oxygen core mass between $\sim$2 and 5\,$\msun$, which forms in single stars of 11--19\,$\msun$ or in Case-B stripped stars of 15--25\,$\msun$ initial mass \citep{Schneider2021}.

\end{document}